\documentclass[12pt]{article}
\usepackage[a4paper,margin=24mm]{geometry}
\usepackage[T1]{fontenc}
\usepackage{lmodern,amsmath,amssymb,graphicx,booktabs,array,tabularx,microtype,authblk}
\usepackage[numbers,sort&compress]{natbib}
\usepackage{pdfpages}
\usepackage[colorlinks=true,allcolors=blue]{hyperref}

\newcommand{\us}{\ensuremath{\mu\mathrm{s}}}
\providecommand{\kcrtS}{k^{S}_{\rm crt}}\providecommand{\kcrtT}{k^{T}_{\rm crt}}\providecommand{\krecS}{k^{S}_{\rm rec}}\providecommand{\krecT}{k^{T}_{\rm rec}}

\title{Laser-threshold magnetic readout\\with metastable spin pairs}
\author[1,*]{Qiang Sun}
\author[1]{David A. Broadway}
\author[1]{Andrew D. Greentree}
\affil[1]{Department of Physics, School of Science, RMIT University, Melbourne, VIC 3001, Australia}
\affil[*]{Email: qiang.sun@rmit.edu.au}
\date{}
\begin{document}
\maketitle
\begin{abstract}
Optically detected magnetic resonance allows solid-state spins to measure magnetic fields at room temperature. Standard fluorescence readout relies on spontaneous emission that spreads over a wide solid angle and is only partly collected, and low spin contrast and weak optical coupling further limit its sensitivity. Laser-threshold magnetometry replaces spontaneous emission with spin-dependent gain in an optical cavity. A spin-dependent shift of the lasing threshold can switch the intensity of a single guided mode. Earlier studies focused on nitrogen-vacancy centres in diamond, where broad emission bandwidth, photoionisation and photonic-integration challenges constrain gain-based operation. Here we explore laser-threshold magnetometry with metastable charge-transfer spin pairs, a general class of spin-1/2 optical cycles, demonstrated by carbon-related emitters in two-dimensional hexagonal boron nitride as an example. Resonant microwave mixing releases population stored in a slow-return pair state back into a separate bright cycle, raising its gain and lowering the lasing threshold at fixed cavity loss. For a selective rate class at loss-to-gain ratio $\chi=0.01$, resonant mixing opens a pump window equal to 9.25\% of the microwave-off threshold. On the bright lasing branch, the cavity amplifies this threshold shift into a continuous field response, giving a shot-noise-limited sensitivity of 66~pT/$\sqrt{\rm Hz}$ at a detected photon rate equivalent to 1~mW. The analytical model turns measured spin kinetics into concrete targets for cavity quality factor, modal overlap and gain-active density. Metastable spin pairs thus emerge as a promising gain medium for laser-threshold magnetometry, opening a route to room-temperature, chip-integrated magnetometers.
\end{abstract}

\section{Introduction}\label{sec:intro}
Quantum sensors can measure weak magnetic fields in applications ranging from navigation and magnetic anomaly detection to magnetoencephalography and materials characterisation~\cite{Degen2017,Canciani2017nav,Boto2018MEG,Barry2020,Wolfowicz2021,Sekiguchi2025,Greentree2027}. Solid-state spin defects, most widely nitrogen-vacancy (NV) centres in diamond, provide room-temperature magnetometry through optically detected magnetic resonance (ODMR)~\cite{Gruber1997,Doherty2013}. Conventional ODMR reads spin-dependent changes in spontaneous fluorescence. Because spontaneous emission spreads over a wide solid angle, poor collection, low spin contrast and weak optical coupling limit the achievable sensitivity~\cite{LeSage2012,Barry2020}. Laser-threshold magnetometry (LTM), proposed by Jeske et al.~\cite{Jeske2016} for diamond NV centres, replaces spontaneous emission with stimulated emission in an optical cavity. When spin-dependent gain shifts the lasing threshold, operating between the resonant and off-resonant thresholds, or on the steep bright output slope above threshold, converts a small change in gain into a large change in optical output.

Subsequent studies have examined LTM using both optical gain and intracavity absorption~\cite{Dumeige2019,RamanNair2021}, as well as spin-dependent pump absorption in an external semiconductor laser~\cite{Webb2021}. Experiments have reported stimulated emission from NV ensembles~\cite{Jeske2017,Savvin2021,RamanNair2020} and its magnetic-field dependence~\cite{Hahl2022}, continuous-wave lasing in a dual-media NV-diamond and semiconductor cavity~\cite{Lindner2024,Rottstaedt2025}, laser-threshold readout with an NV absorber~\cite{Schall2026}, and cavity-enhanced absorption magnetometry~\cite{Dumeige2013,Jensen2014,Chatzidrosos2017}. Despite this progress, diamond-based LTM faces optical and material constraints. Pump-induced photoionisation competes with stimulated emission and limits the available gain~\cite{Jeske2017,Savvin2021}, and NV emission spans a broad phonon sideband. Diamond is also difficult to machine and integrate into photonic heterostructures because of its high refractive index and stress-induced birefringence. Low-birefringence diamond has enabled high-power Raman lasers~\cite{Williams2018,RamanNair2021}. However, those devices rely on specialised ultra-pure crystals, and it is not obvious that high-density NV doping is compatible with the same materials engineering. These constraints prompt exploration of laser-threshold readout with other spin-dependent optical cycles and host materials.

Metastable charge-transfer spin pairs offer a distinct, general class of room-temperature ODMR emitters~\cite{Robertson2025,Kaplan1978,Steiner1989}. In spin-1 NV centres, optical pumping and microwave resonance act within the same ground-state manifold. In a spin pair, by contrast, a bright optical cycle couples to separate metastable spin-1/2 configurations~\cite{Robertson2025}. Microwaves mix these pair configurations, which recombine to the bright cycle at unequal rates~\cite{Boehme2003,McCamey2008}, and thereby change the population available for emission. For weakly coupled pairs with an approximately isotropic Zeeman response and negligible zero-field splitting, the resonance frequency follows the field magnitude to leading order. This scalar frequency response is attractive for mobile sensing; the microwave drive and optical collection can still depend on orientation. Conventional fluorescence ODMR from spin-pair ensembles, however, typically shows low contrast, making threshold amplification an attractive readout route.

Carbon-related emitters in hexagonal boron nitride (hBN) are one example of a solid-state platform for this spin-pair mechanism~\cite{Tran2016,Mendelson2021,Aharonovich2022}. They display room-temperature ODMR in both single defects and wafer-scale thin films~\cite{Stern2022,Scholten2024,Singh2025,Chejanovsky2021,Stern2024,Scholten2025wafer}, and their photodynamics has been parameterised within a charge-transfer spin-pair model~\cite{Robertson2025}. As a layered van der Waals crystal, hBN also brings practical integration advantages: large-area films can be transferred onto low-loss photonic chips or patterned into cavities~\cite{Kim2018,Froch2020,Grudinin2023,Payam2027}, and thin hBN layers have already been used for solid-state magnetic sensing~\cite{Healey2023,Vaidya2023}. We therefore develop the laser-threshold theory for general metastable spin pairs and evaluate concrete device requirements using hBN as our model host.

Here we show through a mean-population and photon-number laser model~\cite{Siegman1986}, grounded in published charge-transfer kinetics~\cite{Robertson2025}, that stored spin-pair population can control laser emission from a separate bright configuration. Resonant microwave mixing releases population from a slowly returning pair state, raises the optical gain and lowers the lasing threshold. The transition that senses the magnetic field and the transition that supplies gain belong to distinct configurations of the same emitter, linked through population storage. We establish the rate-selectivity conditions for threshold control, evaluate magnetic switching and bright-branch counting sensitivity, and map the gain requirements onto cavity quality factor, modal overlap, emitter density and weak-field sensitivity scaling.\footnote{While preparing this manuscript we became aware of a related proposal by Zhang et al.~\cite{Zhang2026molecular}, in which microwave mixing of metastable triplet sublevels in a pentacene-doped molecular crystal modulates its lasing threshold. That scheme differs from ours in the spin system and in its pump and cavity regime.}

The paper is organised as follows. Section~\ref{sec:model} sets out the optical cycle, spin-pair mixing model and threshold relations. Section~\ref{sec:odmr} examines magnetic switching, fractional and absolute threshold shifts, rate controls and the bright-branch counting sensitivity. Section~\ref{sec:realistic} connects the gain-active ensemble to resonator specifications, material benchmarks and scaling prospects for weak-field sensing, and Sec.~\ref{sec:conclusions} discusses the broader significance and outlook. The Supporting Information (SI) gives the derivations, parameter sources, comparison conventions and intrinsic-noise calculations.

\section{Spin-pair gain model}\label{sec:model}
\subsection{Optical cycle and cavity architecture}
\begin{figure}[!t]
\centering\includegraphics[width=0.88\textwidth]{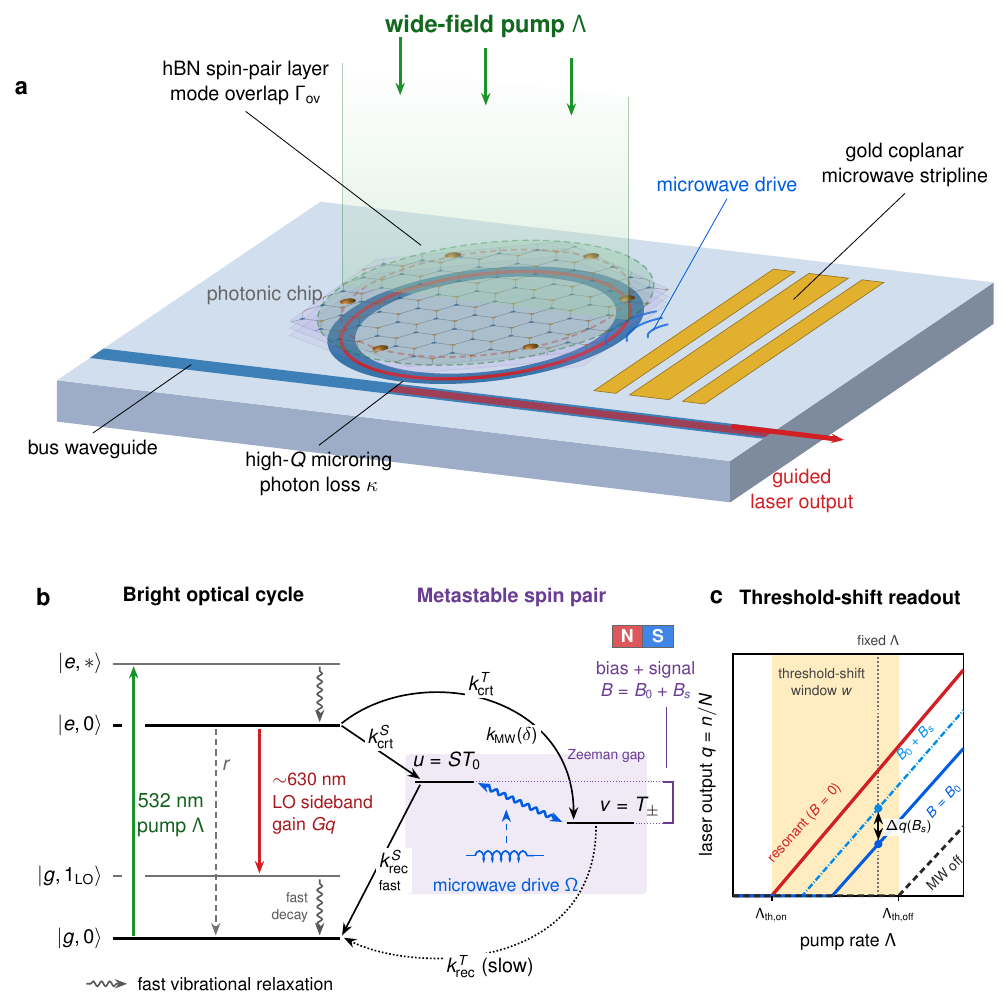}
\caption{Laser-threshold magnetic readout with metastable spin pairs. (a) Planar high-$Q$ microring beneath a translucent hBN spin-pair gain layer. Wide-field optical pumping illuminates the ring, a gold coplanar stripline provides the microwave drive and a bus waveguide extracts the guided laser output. Here $\Gamma_{\rm ov}$ denotes the modal overlap and $\kappa$ the total photon loss rate. (b) Bright optical cycle and metastable spin pair, showing the pump $\Lambda$, radiative return $r$, $\sim 630$~nm LO phonon-sideband gain $Gq$, pair formation rates $\kcrtS$ and $\kcrtT$, and return rates $\krecS$ and $\krecT$. Grey wavy arrows indicate fast vibrational relaxation, which keeps $|g,1_{\rm LO}\rangle$ effectively empty. The microwave drive sets the $u$-$v$ coupling $\Omega$, producing the mixing rate $k_{\rm MW}(\delta)$. The magnet indicates the bias and signal fields $B=B_0+B_s$, measured from spin resonance, which shift the Zeeman gap and hence the detuning $\delta$. (c) Modelled threshold-shift readout, showing $q=n/N$ versus pump $\Lambda$ for the selective rate class at $\chi=0.01$. Resonant mixing lowers the threshold from $\Lambda_{\rm th,off}$ to $\Lambda_{\rm th,on}$, opening the shaded window $w$. At fixed pump, with the bias $B_0$ on the bright branch away from the threshold edge, a signal field $B_s$ changes the output continuously by $\Delta q(B_s)$. Panels (a) and (b) are schematic and not to scale.}
\label{fig:concept}
\end{figure}

We consider a planar microring resonator overlaid by a finite-thickness hBN spin-pair gain layer that overlaps the evanescent cavity field, as shown in Fig.~\ref{fig:concept}a. The microring provides optical feedback and an adjacent bus waveguide extracts guided laser output to a remote detector. A wide-field optical pump illuminates the active ring, while a nearby gold coplanar microwave stripline drives the spins independently of the pump. The modal overlap $\Gamma_{\rm ov}$ enters the effective gain rate $G$, and lasing requires the gain to balance the total photon loss rate $\kappa$, which includes absorption, scattering and waveguide out-coupling.

In the bright optical cycle, 532~nm excitation followed by fast vibrational relaxation to $|e,0\rangle$ gives an effective incoherent pump rate $\Lambda$ from the ground manifold $g$ to the excited state $e$, as displayed in Fig.~\ref{fig:concept}b. Population returns to the ground manifold spontaneously at radiative rate $r$ and through stimulated emission at rate $Gq$ per excited emitter. Spin-pair emission with optical spin readout spans from the violet to the near infrared~\cite{Singh2025}, and we take 630~nm as a representative laser wavelength. This 630~nm transition ends on a longitudinal-optical (LO) phonon sideband level $|g,1_{\rm LO}\rangle$ lying about 176~meV above $|g,0\rangle$~\cite{Wigger2019,Serrano2007}. Its room-temperature thermal occupation is around $10^{-3}$ and vibrational relaxation back to $|g,0\rangle$ is rapid~\cite{Cusco2016}, so the lower laser level stays effectively empty. Pump and emission therefore form a four-level vibronic laser scheme, as in established vibronic solid-state gain media such as Ti:sapphire and alexandrite~\cite{Moulton1986,Walling1980}. Here $q=n/N$, with $n$ the intracavity photon number and $N$ the number of optically coupled, gain-active emitters in the pumped region. In the single-class model, all $N$ emitters share identical spin kinetics and effective optical coupling, and we assume a uniform magnetic signal over the active region.

\subsection{Spin-pair storage and microwave mixing}
Unlike NV centres in diamond, where spin resonance and optical pumping share the same ground-state manifold, a metastable spin pair separates its optical and spin-storage manifolds~\cite{Robertson2025}. Stimulated emission in the bright cycle therefore competes directly with charge-transfer shelving into the metastable pair. Following Robertson et al.~\cite{Robertson2025}, we represent the pair by its antiparallel configuration $u=ST_0$ and parallel configuration $v=T_\pm$. Formation at rates $\kcrtS$ and $\kcrtT$ moves population out of the optical excited state $e$ into these metastable configurations, while recombination at rates $\krecS$ and $\krecT$ returns it to the optical ground state $g$, where it can be pumped again. Population residing in the spin pair is temporarily unavailable for stimulated emission. For positive-contrast pairs, the fluorescence increase under resonant microwave mixing is described by a longer-lived triplet configuration with $\krecS>\krecT$~\cite{Robertson2025}, so population in $v$ stays outside the bright cycle longer than population in $u$.

The microwave drive couples $u$ and $v$ within the metastable manifold, outside the optically pumped bright cycle. In the microwave rotating frame under the rotating-wave approximation, the effective spin Hamiltonian is
\begin{equation}
 \frac{H_s}{\hbar}
 =\begin{pmatrix}-\delta/2&\Omega\\ \Omega&\delta/2\end{pmatrix}_{\{|u\rangle,|v\rangle\}},
 \label{eq:pairHamiltonian}
\end{equation}
where $\delta$ is the angular detuning between the Zeeman transition and the microwave drive, and real $\Omega$ is the off-diagonal angular coupling, giving a population Rabi frequency $f_R=\Omega/\pi$ for an isolated resonant pair. Including spin-coherence decay at rate $\Gamma$, the coherence $c_s=\langle u|\hat\rho|v\rangle$ obeys $\dot c_s=(i\delta-\Gamma)c_s+i\Omega(u-v)$. Eliminating $c_s$ at stationarity yields a Lorentzian mixing rate
\begin{equation}
 k_{\rm MW}(\delta)=\frac{2\Omega^2\Gamma}{\Gamma^2+\delta^2},
 \label{eq:kmw}
\end{equation}
with a full width at half maximum of $\Gamma/\pi$ in ordinary frequency, as derived in SI Secs.~S1.2 and~S1.4. When more population sits in the slowly returning state $v$, resonant mixing moves population into the faster channel $u$, speeds up recombination to $g$ and raises the gain available to the cavity mode.

This separation distinguishes spin-pair LTM from NV gain-based LTM. In the NV cycle, microwave coherence lies between ground-spin branches that are also optically pumped, so optical pumping adds direct Lindblad damping to the spin coherence~\cite{Jeske2016}. Here optical pumping acts only in the separate $g$-$e$ cycle and adds no direct damping term to the $u$-$v$ coherence in this model; $\Gamma$ is bounded below solely by pair return and longitudinal spin relaxation, as shown in SI Sec.~S1.3.

\subsection{Rate competition, laser threshold and operating regimes}
Microwave mixing lowers the laser threshold only when the slow return channel holds more population than the fast one. For $\krecS>\krecT$, microwave mixing reduces total pair storage whenever $\kcrtT/\kcrtS>\krecT/\krecS$~\cite{Kaplan1978,Robertson2025}, giving the bright-on-resonance response of positive-contrast pairs~\cite{Stern2022,Scholten2024}. The mixing drive also needs to compete with recombination and longitudinal spin relaxation $T_1$ to redistribute this stored population.

These competing rates enter the threshold through the stationary storage ratio $K=(u+v)/e$, where $g,e,u,v$ now denote fractional populations with $g+e+u+v=1$. Each cavity photon sees gain at rate $Ge$, so lasing threshold requires $Ge=\kappa$, or $e=\chi$ with loss-to-gain ratio $\chi=\kappa/G$. At lasing onset, optical pumping balances radiative decay and pair formation, $\Lambda g=(r+\kcrtS+\kcrtT)e$. Combining this balance with the pair steady state and population conservation gives
\begin{equation}
 K(m)=\frac{\kcrtS (\krecT+2m)+\kcrtT (\krecS+2m)}{\krecS\krecT+(\krecS+\krecT)m},\qquad
 \Lambda_{\rm th}(m)=\frac{\chi(r+\kcrtS+\kcrtT)}{1-\chi[1+K(m)]},
 \label{eq:storage}
\end{equation}
where $m=k_{\rm MW}(\delta)+1/(2T_1)$ is the total symmetric $u\leftrightarrow v$ transfer rate. A finite positive threshold requires $1-\chi[1+K(m)]>0$. Lowering $K(m)$ frees population back into the bright cycle and reduces $\Lambda_{\rm th}(m)$, as derived in SI Secs.~S1.1-S1.4.

The cavity turns this storage-induced threshold shift into two operating modes, illustrated by the modelled curves in Fig.~\ref{fig:concept}c. When the pump sits between the resonant and off-resonant thresholds, $\Lambda_{\rm th,on}<\Lambda<\Lambda_{\rm th,off}$, the cavity turns on near spin resonance and stays dark far from resonance, acting as a magnetic switch. Continuous magnetometry does not rely on binary on-off switching. Instead, the laser is biased on a smooth bright flank above the local threshold, either inside the window around a bias field $B_0$ or above both thresholds, keeping clear of the noisy threshold edge. Along this bright slope, a small field shift $B_s$ moves the threshold horizontally and produces a continuous change $\Delta q(B_s)$ in output.

In the isotropic Zeeman approximation, with negligible zero-field splitting, the Zeeman resonance of weakly coupled spin-1/2 pairs tracks the total magnetic-field magnitude $|\boldsymbol{B}|$ to leading order. About a local operating bias, the detuning obeys $\delta\simeq c_B B$ with $c_B=2\pi\times 28.02$~GHz/T~\cite{Stern2022,Tiesinga2021}, where $B=B_0+B_s$ is measured from spin resonance: $B_0$ is the bias offset and $B_s$ is the signal field projected along the local transition gradient, $c_B B_s=\nabla_{\boldsymbol{B}}\omega_s\cdot\delta\boldsymbol{B}$. Accordingly, $k_{\rm MW}(0)$ and $B=0$ mark exact spin resonance. Because the field enters the model only through $\delta$, sweeping the microwave frequency at fixed field gives the same response as sweeping the field at fixed microwave frequency. A frequency sweep can therefore locate spin resonance and set the bias offset $B_0$, after which the pump, microwave frequency and bias stay fixed and only $B_s$ changes the output. We next evaluate how rate selectivity, microwave drive and cavity demand shape the switching window, the bright-branch response and the resulting field sensitivity.

\begin{table}[!t]
\centering\small
\caption{Reference inputs for the selective-class results in Figs.~2 and~3. Rates are in $\us^{-1}$ unless stated otherwise. The table distinguishes adopted spin kinetics, the linewidth reference and assumed cavity conditions.}
\label{tab:reference}
\begin{tabularx}{\textwidth}{@{}>{\raggedright\arraybackslash}p{0.31\textwidth}>{\raggedright\arraybackslash}p{0.19\textwidth}>{\raggedright\arraybackslash}X@{}}\toprule
Quantity & Value & Basis\\\midrule
Formation $(\kcrtS,\kcrtT)$ & $(80,40)$ & Robertson et al.~\cite{Robertson2025}, SI Fig.~S12\\
Return $(\krecS,\krecT)$ & $(25,2.5)$ & Same model, return ratio $0.1$\\
Radiative rate $r$; $T_1$ & $500$; $6\,\us$ & Adopted model inputs~\cite{Robertson2025}; $T_1$ is assumed\\
Resonant mixing $k_{\rm MW}(0)$ & $10$ & Selective-class drive~\cite{Robertson2025}\\
Kernel width $\Gamma/\pi$ & $49$~MHz & Reference drawn from film fluorescence ODMR~\cite{Scholten2025wafer}\\
Population Rabi $f_R$ & $8.83$~MHz & Conversion from $k_{\rm MW}(0)$ and $\Gamma$\\
Gain $G$; loss $\kappa$ & $200$; $2$ & Assumed effective rates; $\chi=0.01$\\
Pump; laser wavelength & $532$; $\sim630$~nm & Adopted excitation and LO-sideband output\\
\bottomrule\end{tabularx}
\end{table}

\section{Magnetic switching and field resolution}\label{sec:odmr}
\subsection{Spin resonance at the laser threshold}
The reference inputs are listed in Table~\ref{tab:reference}. The spin rates come from the selective-contrast example of Robertson et al.~\cite{Robertson2025}, while $G$ and $\kappa$ are assumed cavity parameters. The main-text field axes and counting comparison use $\Gamma/\pi=49$~MHz as a common reference taken from the measured hBN-film fluorescence ODMR linewidth~\cite{Scholten2025wafer}. Although the mixing kernel and the measured ODMR line are distinct quantities, this choice fixes a consistent field scale. At this width, $k_{\rm MW}(0)=10\,\us^{-1}$ requires $f_R=8.83$~MHz. SI Table~S1 gives the full provenance and separately lists the narrow-line echo-based examples with $T_2=54(4)$~ns, corresponding to $\Gamma/\pi=5.9$~MHz.

\begin{figure}[!t]
\centering\includegraphics[width=\textwidth]{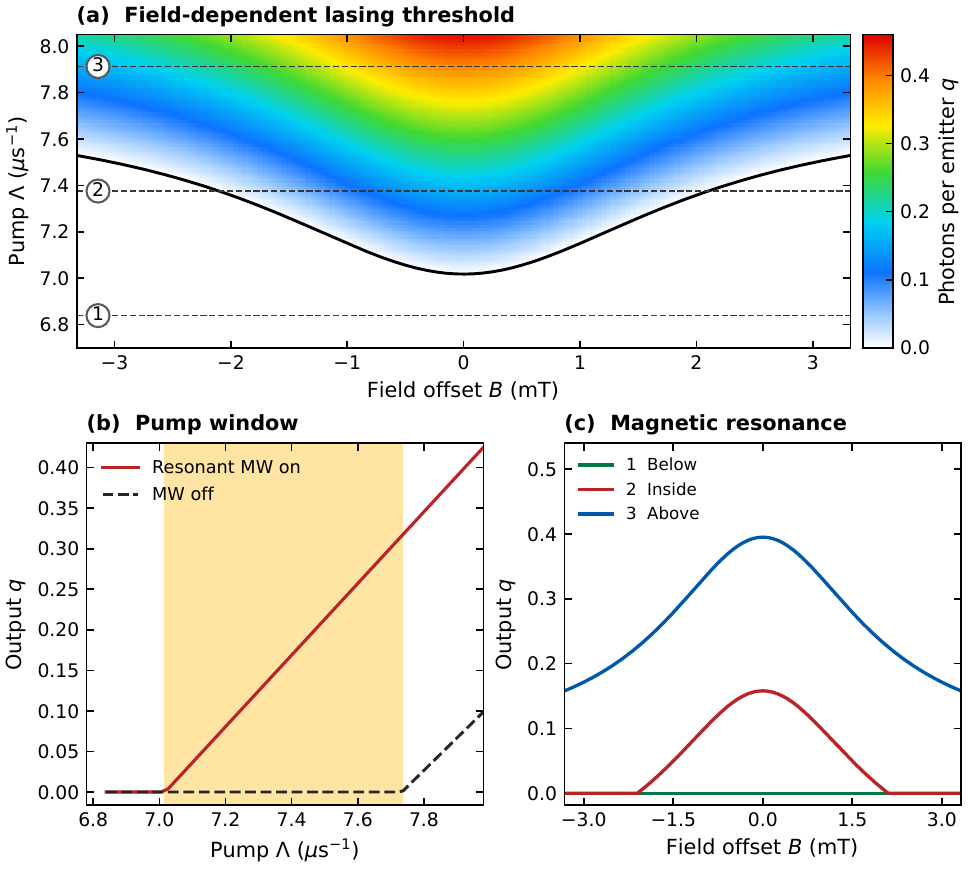}
\caption{Magnetic switching in a selective rate class. (a) Mean cavity photon number per emitter, $q=n/N$, versus field offset and pump rate at $k_{\rm MW}(0)=10\,\us^{-1}$ and $\chi=0.01$. The solid curve marks the lasing threshold, and the numbered dashed lines mark the three pump cuts shown in panel (c). (b) Steady-state output $q$ versus pump rate with the resonant microwave drive on, shown in solid red, and off, shown in dashed black. Resonant mixing lowers the threshold from $7.73\,\us^{-1}$ to $7.02\,\us^{-1}$, opening the shaded 9.25\% window with an absolute shift $\Delta\Lambda_{\rm th}=0.72\,\us^{-1}$. (c) Output $q$ versus field offset at the three pump cuts. Below the window the cavity stays dark, inside it the cavity lases only within $|B|<2.10$~mT, and above it the cavity lases at all fields. Away from the threshold edges, the bright output varies continuously with field, giving the smooth flanks used for linear sensing. The field axes use the 49~MHz mixing width and the local conversion $c_B$.}
\label{fig:switching}
\end{figure}

For these inputs, Eq.~\eqref{eq:storage} gives an off-resonant threshold $\Lambda_{\rm th,off}=7.73\,\us^{-1}$ and a resonant threshold $\Lambda_{\rm th,on}=7.02\,\us^{-1}$, as shown in Fig.~\ref{fig:switching}b. The absolute threshold shift is $\Delta\Lambda_{\rm th}=\Lambda_{\rm th,off}-\Lambda_{\rm th,on}=0.72\,\us^{-1}$, and the fractional pump window is $w=\Delta\Lambda_{\rm th}/\Lambda_{\rm th,off}=9.25\%$. The pump selects one of three regimes, as shown in Figs.~\ref{fig:switching}a and~\ref{fig:switching}c. At $\Lambda=6.84\,\us^{-1}$, below both thresholds, the cavity stays dark at all fields. At the midpoint pump of $7.38\,\us^{-1}$, lasing turns on for $|B|<2.10$~mT and turns off outside this interval, giving unity mean-field switching contrast together with steep flanks inside the bright region. At $\Lambda=7.91\,\us^{-1}$, above both thresholds, the laser remains bright at all detunings and the magnetic field smoothly modulates its output, providing a continuous flank above threshold for linear sensing.

\subsection{Rate and cavity control of the switching window}\label{sec:windowcontrol}
The switching window matters because it measures how far the spin state can move the lasing threshold. A wider window lets switching tolerate larger drifts in pump rate and cavity loss. On the bright branch, the field sensitivity depends on this shift per unit field, so a wider window helps sensing only if the field range over which the threshold drops does not broaden at the same rate.

In the positive-contrast regime, Eq.~\eqref{eq:storage} gives closed-form expressions for both the fractional window $w$ and the absolute threshold difference $\Delta\Lambda_{\rm th}$,
\begin{equation}
 w=\frac{\chi\,\Delta K}{1-\chi(1+K_{\rm on})},\qquad
 \Delta\Lambda_{\rm th}=\frac{\chi^2(r+\kcrtS+\kcrtT)\Delta K}{[1-\chi(1+K_{\rm off})][1-\chi(1+K_{\rm on})]},
 \label{eq:window}
\end{equation}
where $\Delta K=K_{\rm off}-K_{\rm on}$, $K_{\rm off}=K(1/(2T_1))$ and $K_{\rm on}=K(k_{\rm MW}+1/(2T_1))$. For a single rate class, the released storage saturates with microwave drive as
\begin{equation}
 \Delta K=\frac{(\krecS-\krecT)(\kcrtT\krecS-\kcrtS\krecT)}{(\krecS+\krecT)^2k_{\rm sat}}\,\frac{k_{\rm MW}}{k_{\rm MW}+k_{\rm sat}},\qquad
 k_{\rm sat}=\frac{\krecS\krecT}{\krecS+\krecT}+\frac{1}{2T_1}.
 \label{eq:dK}
\end{equation}
Here $k_{\rm sat}$ is the storage-release scale: the drive releases a fraction $k_{\rm MW}/(k_{\rm MW}+k_{\rm sat})$ of the available storage difference.

\begin{figure}[!t]
\centering\includegraphics[width=0.92\textwidth]{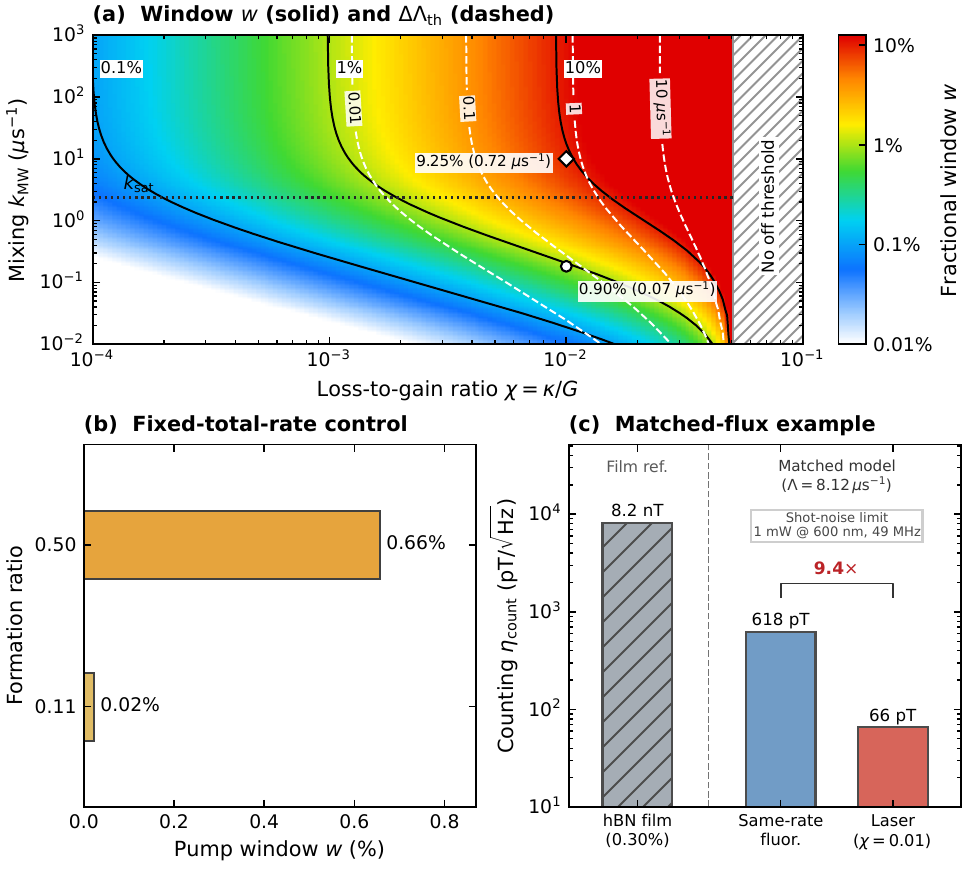}
\caption{Rate control and single-point counting comparison. (a) Fractional pump window $w$ and absolute threshold shift $\Delta\Lambda_{\rm th}$ versus resonant mixing $k_{\rm MW}$ and cavity demand $\chi=\kappa/G$ for the selective class. The colour scale and solid black contours at 0.1, 1 and 10\% show $w$, while white dashed contours at 0.01, 0.1, 1 and $10\,\us^{-1}$ show $\Delta\Lambda_{\rm th}$. Hatching marks $\chi\geq\chi_{\rm off}$, where no finite off-resonant threshold exists, and the dotted line marks $k_{\rm sat}$. The circle and diamond locate the weak and main drives at $\chi=0.01$, each labelled with $w$ and $\Delta\Lambda_{\rm th}$. (b) Pump window when only formation branching changes, from $\kcrtT/\kcrtS=0.11$ to 0.50, at fixed total formation and return rates, return ratio 0.10, $\chi=0.01$ and $k_{\rm MW}(0)=0.182\,\us^{-1}$. (c) Illustrative single-point comparison of shot-noise-limited counting sensitivity on a logarithmic axis, normalised to an equal detected photon rate equivalent to 1~mW at 600~nm. Left of the dashed divider, the hatched bar gives the film fluorescence reference of 8.2~nT/$\sqrt{\rm Hz}$, inferred from the 49~MHz linewidth and 0.30\% contrast of Scholten et al.~\cite{Scholten2025wafer}. Right of the divider, the matched selective-class pair uses $\Lambda=8.12\,\us^{-1}$, 5\% above $\Lambda_{\rm th,off}$, with $k_{\rm MW}(0)=10\,\us^{-1}$ and a 49~MHz mixing width. Cavity-free fluorescence reaches 618~pT/$\sqrt{\rm Hz}$ and smooth-branch laser readout at $\chi=0.01$ reaches 66~pT/$\sqrt{\rm Hz}$, each at its optimal detuning. The 9.4-fold ratio isolates threshold conversion at this operating point; intrinsic laser noise is discussed in Sec.~\ref{sec:realistic}.}
\label{fig:window}
\end{figure}

Both the fractional window $w$, shown as solid contours, and the absolute threshold shift $\Delta\Lambda_{\rm th}$, shown as dashed contours, are mapped over cavity demand $\chi=\kappa/G$ and resonant mixing $k_{\rm MW}$ for the selective class with $k_{\rm sat}=2.36\,\us^{-1}$, as displayed in Fig.~\ref{fig:window}a. Lowering the drive from $10$ to $0.182\,\us^{-1}$ at $\chi=0.01$ narrows the fractional window from 9.25\% to 0.90\% and reduces $\Delta\Lambda_{\rm th}$ from $0.72$ to $0.07\,\us^{-1}$. Driving well above $k_{\rm sat}$ releases progressively less additional storage, and $w$ saturates near 11.2\% at $\chi=0.01$.

Higher optical gain does not always widen the threshold contrast. In the high-gain limit $\chi=\kappa/G\to 0$, both the fractional window, scaling as $w\propto\chi$, and the absolute threshold shift, scaling as $\Delta\Lambda_{\rm th}\propto\chi^2$, go to zero. The reason is that a very small $\chi$ requires only a tiny excited fraction $e=\chi$ to reach threshold, so the shelved pair population $u+v=K\chi$ is also small and releasing it barely changes the ground-state population available for pumping. Raising $\chi$ toward the off-resonant ceiling $\chi_{\rm off}=1/(1+K_{\rm off})$ enlarges both $w$ and $\Delta\Lambda_{\rm th}$, at the cost of a higher required pump. Strong threshold control therefore depends on matching cavity loss to gain rather than maximising gain alone.

Branching selectivity gives a separate kinetic control at fixed drive and cavity demand. Holding the total formation rate, total return rate, return ratio of 0.10, cavity demand $\chi=0.01$ and weak drive $k_{\rm MW}(0)=0.182\,\us^{-1}$ fixed, changing only the formation ratio $\kcrtT/\kcrtS$ from 0.11 to 0.50 widens the window from 0.02\% to 0.66\%, as shown in Fig.~\ref{fig:window}b. The microscopic design criterion is thus the mismatch between formation and return selectivity. SI Secs.~S1.5-S1.6 and~S2.3 give the inversion of Eq.~\eqref{eq:window} from measured rates to cavity and pump specifications. Cavity demand, drive and branching selectivity thus set how far the spins can move the threshold, the quantity behind both the switching margin and the bright-branch slope in Sec.~\ref{sec:readoutcomparison}.

\subsection{Bright-branch response and counting sensitivity}\label{sec:readoutcomparison}
The same population redistribution gives a field-dependent intensity along the smooth lasing branch. While $w$ and $\Delta\Lambda_{\rm th}$ measure threshold separation, continuous magnetic sensitivity depends on the output slope and its noise. Under ideal Poisson counting, $\eta_{\rm count}=\sqrt R/|R_B|$, where $R$ is the detected photon rate and $R_B=\partial R/\partial B$~\cite{Dreau2011,Barry2020}. Because this figure of merit depends on pump rate, cavity demand, linewidth and spin kinetics, Fig.~\ref{fig:window}c shows one concrete single-point comparison normalised to an equal detected photon rate equivalent to 1~mW at 600~nm.

Left of the dashed divider in Fig.~\ref{fig:window}c, the 49~MHz linewidth and 0.30\% contrast reported for a wafer-scale hBN spin-pair film by Scholten et al.~\cite{Scholten2025wafer} correspond to an ideal counting sensitivity of 8.2~nT/$\sqrt{\rm Hz}$ at this detected photon rate. Right of the divider, we compare cavity-free fluorescence and smooth-branch laser readout at $\chi=0.01$ for the same selective rate class, pump $\Lambda=8.12\,\us^{-1}$, lying 5\% above $\Lambda_{\rm th,off}$, microwave drive and 49~MHz kernel width, each at its best smooth detuning. Under these matched conditions, fluorescence gives 618~pT/$\sqrt{\rm Hz}$ and laser readout gives 66~pT/$\sqrt{\rm Hz}$. The 9.4-fold improvement isolates the threshold-induced gain in magnetic information per detected photon at this operating point. The threshold-induced gain follows from the bright-branch solution of SI Sec.~S1.4, which can be written as $q=(r+\kcrtS+\kcrtT)[\Lambda/\Lambda_{\rm th}(B)-1]/G$. The fractional output change is therefore $\Lambda/(\Lambda-\Lambda_{\rm th})$ times the fractional threshold shift. At the laser's best smooth detuning, the pump lies 11.9\% above the local threshold, making this factor 9.4. Cavity-free fluorescence lacks this factor, because its fractional response to the same storage change stays within about 6\% of the fractional threshold shift. Both values use the ideal shot-noise convention of SI Sec.~S5; collection efficiency, intrinsic laser fluctuations and device scale are discussed in Sec.~\ref{sec:realistic}.

\section{Optical gain and resonator requirements}\label{sec:realistic}
Spin-pair control of the laser requires optical gain to exceed cavity loss near resonance and stay below it off resonance at the same pump. The storage mechanism therefore places a joint requirement on gain-active emitter density, modal overlap and loaded cavity quality factor. We first link the rate model to these optical quantities, then evaluate ensemble dilution, component benchmarks and sensitivity scaling.

\subsection{Sideband gain and optical confinement}
Optical pumping at 532~nm and laser emission on the 630~nm LO phonon sideband address distinct vibronic transitions, as shown in Fig.~\ref{fig:concept}b, with rapid lower-level decay keeping reabsorption negligible. Stimulated emission depletion of individual hBN colour centres gives an effective cross-section scale of $(5.5\pm3.2)\times10^{-17}$~cm$^2$~\cite{Khatri2021}, and we take its central value as an optical proxy. Direct measurement of ensemble net modal gain at 630~nm, together with any competing excited-state absorption or photo-induced charge instability under strong 532~nm pumping~\cite{Shotan2016}, remains an open experimental task. An independent estimate combining published photoluminescence (PL), spectral sideband fraction and ensemble population inputs gives a full-excitation gain coefficient $\sigma\rho=0.017$-0.17~cm$^{-1}$ on the LO sideband~\cite{Scholten2025wafer,Robertson2025,Mendelson2021,McCumber1964b,Payne1992,Wigger2019,Exarhos2017}, as detailed in SI Sec.~S4.

For group index $n_g$, modal overlap $\Gamma_{\rm ov}$ and a density $\rho_{630}$ of emitters supplying gain to the selected 630~nm band, the gain and photon-loss rates are
\begin{equation}
 G=\frac{c}{n_g}\Gamma_{\rm ov}\sigma_{630}\rho_{630},
 \qquad
 \kappa=\frac{2\pi c}{\lambda Q_L}.
 \label{eq:gainloss}
\end{equation}
Here $Q_L$ is the loaded quality factor, including waveguide output coupling as well as intrinsic and film-induced loss, and $\rho_{630}$ counts gain-contributing centres rather than all defects or only excited emitters. Equation~\eqref{eq:gainloss} converts any cavity demand $\chi=\kappa/G$ into material requirements. SI Sec.~S4.4 gives worked examples.

\subsection{Gain-active density and ensemble response}\label{sec:ensemble}
Emitters of all rate classes contribute to $\rho_{630}$ if they supply gain to the selected cavity mode, whereas only spin-responsive classes change that gain with magnetic field. Spin-inactive emitters add field-independent background gain, and inhomogeneous broadening reduces the fraction of pairs mixed at a single microwave frequency. Models constrained jointly by the 49~MHz linewidth and 0.30\% contrast of present hBN films give windows of 0.05-0.16\% at $\chi=0.01$~\cite{Robertson2025,Scholten2024,Scholten2025wafer}. Practical threshold switching thus needs both sufficient total gain-active density and a sufficiently responsive spin-pair fraction, as analysed in SI Sec.~S3 and Fig.~S1. Following Sec.~\ref{sec:windowcontrol}, switching in such films calls for pump rate and cavity demand held within a few parts in $10^4$ at the window midpoint. Continuous readout relaxes this requirement: above both thresholds the cavity still amplifies the remaining fractional threshold shift by about $\Lambda/(\Lambda-\Lambda_{\rm th})$, and spin-inactive emitters still add gain towards threshold. Selecting or enriching the spin-responsive emitters widens the window back towards the 9.25\% of the selective class.

\subsection{Resonator design and photonic integration}
\begin{figure}[!t]
\centering\includegraphics[width=\textwidth]{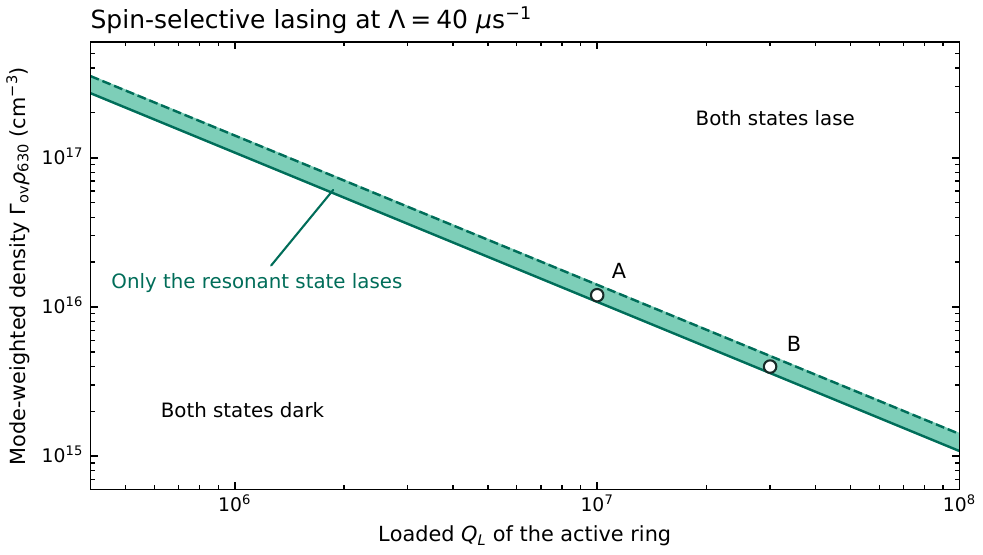}
\caption{Spin-selective lasing band in loaded cavity quality factor and mode-weighted gain-active density. At fixed pump $\Lambda=40\,\us^{-1}$ and $k_{\rm MW}(0)=10\,\us^{-1}$, the solid and dashed boundaries mark lasing onset on resonance and with the microwaves off, respectively. Within the shaded band, spin resonance switches the mode on. Points A and B are conditional designs that assume the central cross-section, the selective rates and modal overlaps of 0.20 for A and 0.30 for B, as detailed in SI Sec.~S4.5.}
\label{fig:design}
\end{figure}

At fixed pump, spin-selective lasing occupies a finite band in $Q_L\Gamma_{\rm ov}\rho_{630}$, as shown in Fig.~\ref{fig:design}. Below this band the cavity stays dark even on resonance; above it the mode lases both on and off resonance. For the selective class at $\Lambda=40\,\us^{-1}$ and $k_{\rm MW}(0)=10\,\us^{-1}$, the band spans $1.08$ to $1.41\times10^{23}$~cm$^{-3}$ at the central cross-section. This 30\% band is a device-parameter interval at fixed pump, distinct from the 9.25\% pump window at fixed $\chi=0.01$.

Two design points show the resonator-material trade-off. At point A, setting $Q_L=10^7$, $\Gamma_{\rm ov}=0.20$ and $\rho_{630}=6.0\times10^{16}$~cm$^{-3}$, which corresponds to $\chi=0.03324$, gives resonant and off-resonant thresholds of $33.65$ and $60.48\,\us^{-1}$, so $\Lambda=40\,\us^{-1}$ lies inside the switching interval. At point B, raising $Q_L$ to $3\times10^7$ and $\Gamma_{\rm ov}$ to $0.30$ lowers the required density to $1.20$-$1.57\times10^{16}$~cm$^{-3}$, as detailed in SI Sec.~S4.5. Both points assign the selective rate class to the whole gain-active ensemble. A direct test is to measure the small-signal modal gain of the pumped device with the microwaves off and on resonance: at point A the model predicts that the net modal gain changes sign at fixed pump.

Published photonic benchmarks set the engineering baseline. Bare silicon-nitride microrings have reached loaded $Q_L=2.8\times10^7$ at 674~nm~\cite{Chauhan2022ring}. A visible hBN-loaded silicon-nitride ring reached $Q_L=1512$~\cite{Parto2022ring}, showing that hBN transfer and film-induced scattering belong in the cavity loss budget. Narrowing the gap toward bare silicon-nitride quality factors calls for large-radius low-confinement waveguides, smooth wafer-scale hBN films and low-loss encapsulation.

Materials processing can raise both gain-active density and spin selectivity. Irradiation before annealing increased visible-emitter surface density nearly fivefold, from $0.004$ to $0.019\,\mu$m$^{-2}$~\cite{Sindhuraj2025}, and carbon enrichment with oxygen annealing raised the spin-active fraction without increasing total spot count~\cite{Whitefield2026}. Multi-wavelength optical control of ODMR and photodynamics~\cite{Zhigulin2026,Singh2025} provides another way to address favourable rate classes selectively.

\subsection{Prospects for weak-field sensing}
On the bright lasing branch, magnetic sensitivity is set jointly by the output slope and the output intensity noise,
\begin{equation}
 \chi=\frac{2\pi n_g}{\lambda Q_L\Gamma_{\rm ov}\sigma_{630}\rho_{630}},
 \qquad R=\epsilon\kappa Nq,\qquad
 \eta(f)=\frac{\sqrt{S_R(f)}}{|H_B(f)|}.
 \label{eq:readout}
\end{equation}
Here $R$ is the detected photon rate in s$^{-1}$, $H_B(f)$ is its linear response to a signal field at frequency $f$, and $S_R(f)$ is its two-sided noise power spectral density. The detection fraction $\epsilon=\eta_d\kappa_{\rm out}/\kappa$ is the fraction of all cavity photon losses captured by the detector, combining the waveguide out-coupling ratio $\kappa_{\rm out}/\kappa$ with detector quantum efficiency $\eta_d$. In an overcoupled, low-intrinsic-loss resonator, $\epsilon$ can approach unity, well above typical free-space fluorescence ODMR collection below 10\%, whereas an undercoupled or lossy hybrid ring operates at smaller $\epsilon$. SI Secs.~S4.6 and~S5 give the stationary-response and intrinsic-noise calculations.

For reference ring A, with a $1$~cm pumped circumference, $1\,\mu$m active width and $90$~nm film thickness giving an active volume of $900\,\mu\text{m}^3$, the mode contains $N=5.40\times10^7$ gain-active emitters. With the intensity-to-pump conversion of Robertson et al.~\cite{Robertson2025}, $\Lambda=40\,\us^{-1}$ corresponds to about $1.2$~kW\,cm$^{-2}$ at 532~nm, or about $0.12$~W delivered to the $1\text{ cm}\times 1\,\mu\text{m}$ active strip, which calls for pump light shaped to the ring or guided in-plane rather than a uniform wide-field spot. With the 49~MHz mixing kernel, $\epsilon=0.10$ and bias $B_0=0.8B_{\rm edge}=1.20$~mT, the ring delivers $1.76\,\mu$W of detected 630~nm light. Intrinsic emitter and cavity fluctuations add to the counting noise at this output, and biasing further from the threshold edge reduces their contribution, as analysed in SI Sec.~S5.3.

A larger active mode with a narrower spin line reaches the picotesla scale. The narrow-line example given in SI Sec.~S5.2 uses $N=1.27\times10^{12}$, corresponding to a mode area of order $10^4$-$10^5\,\mu\text{m}^2$, together with $\epsilon=0.10$ and a 5.9~MHz mixing width inferred from the reported Hahn-echo coherence time $T_2=54(4)$~ns~\cite{Robertson2025}. At midpoint pump and half-boundary bias, it emits about $8$~mW of 600~nm-equivalent detected power and reaches $13$~pT/$\sqrt{\rm Hz}$ with intrinsic intensity fluctuations included.

The femtotesla regime calls for joint gains in response and noise. At fixed intensive laser dynamics, the linear sensitivity scales as
\begin{equation}
 \eta \propto \frac{\Gamma}{\sqrt{N}}\,F_{\rm noise},
 \label{eq:scaling}
\end{equation}
where $F_{\rm noise}=\sqrt{S_R/R}$ is the excess intensity-noise amplitude factor above the shot-noise limit. Increasing the number of coupled emitters and reducing excess intensity noise can improve the sensitivity, while the spin kinetics bound the linewidth at $\Gamma/\pi\geq 4.4$~MHz for the reference rates (SI Sec.~S1.3). SI Sec.~S5.3 gives the response and noise budget for 500 and 100~fT/$\sqrt{\rm Hz}$ at 100~Hz.

\section{Conclusions}\label{sec:conclusions}
A laser-threshold magnetometer needs spin-dependent optical gain that shifts the lasing threshold cleanly and a cavity that routes the output into a guided mode. We have shown that metastable charge-transfer spin pairs can supply such gain while separating the spin-sensing manifold from the bright optical cycle. For $\krecS>\krecT$, mixing lowers the threshold when $\kcrtT/\kcrtS>\krecT/\krecS$: the slower state releases stored population into the bright cycle. Reversing the branching inequality raises the threshold instead; equal branching ratios leave it unchanged. The analytical storage relations give both the fractional window $w$ and the absolute threshold shift $\Delta\Lambda_{\rm th}$, showing that excessive optical gain as $\chi\to 0$ suppresses both quantities so that strong threshold control depends on matching cavity loss to gain. On the bright branch, the cavity amplifies the fractional threshold shift by $\Lambda/(\Lambda-\Lambda_{\rm th})$, giving a shot-noise-limited sensitivity of 66~pT/$\sqrt{\rm Hz}$ at a detected photon rate equivalent to 1~mW.

This work connects two lines of research that have so far developed separately, spin-pair ODMR in two-dimensional materials and laser-threshold magnetometry with NV centres in diamond. Its analytical relations turn measured spin kinetics into concrete targets for cavity quality factor, modal overlap and gain-active density, and predict a clear experimental signature, a lasing threshold that moves on microwave resonance. Larger modes, narrower spin lines and lower excess intensity noise chart a route towards femtotesla sensitivity. Because hBN films can be transferred onto low-loss silicon-nitride photonics, and pairs with a nearly isotropic Zeeman response track the field magnitude to leading order, the scheme points towards wafer-scale sensor arrays whose guided outputs are routed on chip. The storage mechanism also applies beyond hBN, to organic semiconductors and conjugated polymers with room-temperature polaron- or radical-pair recombination and to other wide-bandgap defect pairs.

\section*{AI disclosure statement}
During this work, the authors used Claude (Anthropic) to assist with editing the manuscript text, checking derivations, checking Mathematica and Python scripts used for the numerical calculations, and checking references. The authors reviewed, validated and critically assessed all AI-assisted outputs and take full responsibility for the content of the manuscript.

\bibliographystyle{unsrtnat}
\bibliography{references}

\clearpage


\section*{Supplementary material}

# Supporting Information
Laser-threshold magnetic readout
with metastable spin pairs


Qiang Sun[1,*], David A. Broadway[1], and Andrew D. Greentree[1]

[1]*Department of Physics, School of Science, RMIT University, Melbourne, VIC 3001, Australia*
[*]*Email: qiang.sun@rmit.edu.au*


## S1 Model and threshold relations

### S1.1 Variables and conventions

For each emitter class, the fractional populations satisfy $g + e + u + v = 1$. The normalised cavity photon number is $q = n/N$, where $N$ counts all optically coupled emitters supplying gain to the selected cavity mode, including spin-inactive classes when present. Under the equal-weight approximation, all classes share the same effective cross-section and optical coupling weight, so the number fractions $p_j = N_j/N$ sum to unity and $G$ is the gain rate for a fully excited ensemble. The selective class contains only spin-active emitters. In a device with unequal optical weights, $p_j$ is replaced by coupling-weighted gain fractions.

The pump $\Lambda$, gain $G$, photon loss $\kappa$ and spin-coherence decay $\Gamma$ are given in $\mu\mathrm{s}^{-1}$. The microwave coupling $\Omega$ and detuning $\delta$ are angular rates in $\mathrm{rad}\,\mu\mathrm{s}^{-1}$. With $H_{uv}/\hbar = \Omega$, the population Rabi frequency of an isolated resonant pair is $f_R = \Omega/\pi$ MHz. About a bias field, the local field conversion is [1, 2]

$$B = B_0 + B_s, \qquad \delta \simeq c_B B, \qquad c_B = \frac{1}{5.68}\,\mathrm{rad}\,\mu\mathrm{s}^{-1}\mu\mathrm{T}^{-1} = 2\pi \times 28.02\,\mathrm{GHz/T}. \tag{S1}$$

Here $B = 0$ marks exact microwave resonance. Linear magnetometry operates on a smooth flank, because the symmetric resonance centre has zero first-order magnetic slope.

The main-text field axes use a common mixing-kernel width $\Gamma/\pi = 49$ MHz. In fluorescence ODMR, the measured linewidth also depends on microwave drive and optical saturation [3, 4]. The separate narrow-line benchmark uses $\Gamma = 1/T_2$ with the reported Hahn-echo coherence time $T_2 = 54(4)$ ns [5]; echo and continuous-wave measurements probe different dephasing conditions [6, 7]. The model tracks emitter populations, spin coherence and the mean cavity photon number, and Sec. S5 defines the ideal Poisson benchmark and intrinsic-noise spectrum.

### S1.2 Population and coherence equations

The rate and coherence equations correspond to the optical cycle and metastable pair in main-text Fig. 1b coupled to the cavity in main-text Fig. 1a. Here $r$ is the radiative decay rate, $(k_{\mathrm{crt}}^S, k_{\mathrm{crt}}^T)$ are the formation rates $e \to (u, v)$ and $(k_{\mathrm{rec}}^S, k_{\mathrm{rec}}^T)$ are the recombination

rates $(u, v) \to g$. We write the $u$-$v$ spin coherence as $c_s = \langle u|\hat{\rho}|v\rangle = x + iy$ and denote the longitudinal relaxation rate per direction by $m_0 = 1/(2T_1)$, where $T_1$ is the spin-lattice relaxation time. The cavity mode enters through the normalised photon number $q$. Under the rotating-wave approximation, the effective spin Hamiltonian and emitter master equation at fixed $q$ are

$$H_s/\hbar = \begin{pmatrix} -\delta/2 & \Omega \\ \Omega & \delta/2 \end{pmatrix}_{\{u,v\}}, \qquad \dot{\hat{\rho}} = -\frac{i}{\hbar}[H_s, \hat{\rho}] + \sum_j \mathcal{D}[L_j(q)]\hat{\rho}, \tag{S2}$$

with the Lindblad dissipator defined in Sec. S1.3 and the jump operators

$$\begin{aligned}
L_p &= \sqrt{\Lambda}|e\rangle\langle g|, & L_r &= \sqrt{r}|g\rangle\langle e|, & L_{\text{st}} &= \sqrt{Gq}|g\rangle\langle e|, \\
L_{\text{crt},S} &= \sqrt{k^S_{\text{crt}}}|u\rangle\langle e|, & L_{\text{crt},T} &= \sqrt{k^T_{\text{crt}}}|v\rangle\langle e|, & L_{\text{rec},S} &= \sqrt{k^S_{\text{rec}}}|g\rangle\langle u|, \\
L_{\text{rec},T} &= \sqrt{k^T_{\text{rec}}}|g\rangle\langle v|, & L_{uv} &= \sqrt{m_0}|u\rangle\langle v|, & L_{vu} &= \sqrt{m_0}|v\rangle\langle u|, \\
L_\varphi &= \sqrt{\gamma_\varphi/2}(|u\rangle\langle u| - |v\rangle\langle v|).
\end{aligned} \tag{S3}$$

The stimulated-emission operator $L_{\text{st}}$ describes return to $g$ after rapid vibrational relaxation on the lower sideband level, adding $Gq$ to the $e \to g$ rate. Together with the cavity photon equation, Eqs. (S2) and (S3) give the coupled population, coherence and photon-number system:

$$\dot{g} = -\Lambda g + (r + Gq)e + k^S_{\text{rec}}u + k^T_{\text{rec}}v, \tag{S4}$$

$$\dot{e} = \Lambda g - (r + k^S_{\text{crt}} + k^T_{\text{crt}} + Gq)e, \tag{S5}$$

$$\dot{u} = k^S_{\text{crt}}e - k^S_{\text{rec}}u + m_0(v - u) - 2\Omega y, \tag{S6}$$

$$\dot{v} = k^T_{\text{crt}}e - k^T_{\text{rec}}v + m_0(u - v) + 2\Omega y, \tag{S7}$$

$$\dot{x} = -\Gamma x - \delta y, \tag{S8}$$

$$\dot{y} = \delta x - \Gamma y + \Omega(u - v), \tag{S9}$$

$$\dot{q} = (Ge - \kappa)q. \tag{S10}$$

Because the selected laser transition terminates on a longitudinal-optical (LO) phonon sideband whose occupation remains negligible [8–10], the first four right-hand sides sum identically to zero and conserve population. Complete positivity of the Lindblad dynamics requires [11]

$$\Gamma \geq (k^S_{\text{rec}} + k^T_{\text{rec}})/2 + 1/(2T_1). \tag{S11}$$

The adopted $\Gamma$ satisfies this floor for all reference rate sets. At fixed $\Gamma$, a finite $T_1$ reduces the remaining pure-dephasing rate $\gamma_\varphi$. As shown next, optical pumping in the separate $g$-$e$ cycle adds no direct damping term to the metastable coherence.

## S1.3 Coherence placement in the pair and NV cycles

For a jump operator $L$, the Lindblad dissipator acting on the density matrix $\hat{\rho}$ is [11–13]

$$\mathcal{D}[L]\hat{\rho} = L\hat{\rho}L^\dagger - \tfrac{1}{2}\{L^\dagger L, \hat{\rho}\}. \tag{S12}$$

In the spin-pair cycle, the optical pump $L_p = \sqrt{\Lambda}|e\rangle\langle g|$ acts only on $|g\rangle$ and $|e\rangle$, so both $L_p\hat{\rho}L_p^\dagger$ and $\{L_p^\dagger L_p, \hat{\rho}\}$ have zero $u, v$ matrix elements. The formation jumps originate from $|e\rangle$ and likewise leave the $u$-$v$ coherence undamped. Recombination jumps $\sqrt{k^S_{\text{rec}}}|g\rangle\langle u|$ and

$\sqrt{k_{\mathrm{rec}}^T}|g\rangle\langle v|$ damp the coherence at $(k_{\mathrm{rec}}^S + k_{\mathrm{rec}}^T)/2$, while the two symmetric spin-relaxation jumps at rate $m_0 = 1/(2T_1)$ add $m_0$. Hence

$$\left(\mathcal{D}[L_p]\hat{\rho}\right)_{uv} = 0, \qquad \Gamma = \frac{k_{\mathrm{rec}}^S + k_{\mathrm{rec}}^T}{2} + \frac{1}{2T_1} + \gamma_\varphi, \quad \gamma_\varphi \geq 0, \tag{S13}$$

where $\gamma_\varphi$ is the pure-dephasing rate. This relation sets the positivity bound of Eq. (S11). With the reference inputs, the lower limit on the kernel FWHM is $[(25+2.5)/2+1/(2\times 6)]/\pi \simeq 4.4$ MHz. The 5.9 MHz example uses the same rates and satisfies this constraint.

By contrast, in an incoherently pumped NV cycle with ground-spin states $|0\rangle$ and $|1\rangle$, independent pump jumps $L_{p,j} = \sqrt{P_j}|e_j\rangle\langle j|$ act directly on the states that carry the microwave coherence and yield

$$\dot{\hat{\rho}}_{01}\Big|_{\mathrm{pump}} = -\frac{P_0 + P_1}{2}\hat{\rho}_{01}. \tag{S14}$$

This reproduces the pump-damping term in Eq. (6) of Jeske et al. [10], where $P_0 = \Lambda_{12}$ and $P_1 = \Lambda_{45}$. In the spin pair, the coherence carries zero direct pump-induced Lindblad damping, although the populations and fluorescence ODMR linewidths still depend on the pump rate.

## S1.4 Stationary storage and the lasing branch

In steady state, Eqs. (S8)-(S9) give $x = -\delta y/\Gamma$ and

$$y = \frac{\Omega\Gamma(u - v)}{\Gamma^2 + \delta^2}, \qquad 2\Omega y = k_{\mathrm{MW}}(u - v). \tag{S15}$$

Eliminating the coherence therefore produces the Lorentzian microwave mixing rate [11]

$$k_{\mathrm{MW}} = \frac{2\Omega^2\Gamma}{\Gamma^2 + \delta^2}, \qquad m = k_{\mathrm{MW}} + \frac{1}{2T_1}, \tag{S16}$$

whose full width at half maximum is $\Gamma/\pi$ in ordinary frequency. This reduction is exact at stationarity; our stability, linear-response and noise calculations still retain the full six-variable dynamics of Eqs. (S4)-(S10) with explicit $(x, y)$ coherence. With total symmetric $u \leftrightarrow v$ transfer rate $m = m_0 + k_{\mathrm{MW}}$, the pair populations obey

$$\begin{pmatrix} k_{\mathrm{rec}}^S + m & -m \\ -m & k_{\mathrm{rec}}^T + m \end{pmatrix} \begin{pmatrix} u \\ v \end{pmatrix} = e \begin{pmatrix} k_{\mathrm{crt}}^S \\ k_{\mathrm{crt}}^T \end{pmatrix}. \tag{S17}$$

Inverting this $2 \times 2$ matrix gives

$$\frac{u}{e} = \frac{k_{\mathrm{crt}}^S(k_{\mathrm{rec}}^T + m) + mk_{\mathrm{crt}}^T}{k_{\mathrm{rec}}^S k_{\mathrm{rec}}^T + (k_{\mathrm{rec}}^S + k_{\mathrm{rec}}^T)m}, \quad \frac{v}{e} = \frac{k_{\mathrm{crt}}^T(k_{\mathrm{rec}}^S + m) + mk_{\mathrm{crt}}^S}{k_{\mathrm{rec}}^S k_{\mathrm{rec}}^T + (k_{\mathrm{rec}}^S + k_{\mathrm{rec}}^T)m}. \tag{S18}$$

Adding the two ratios yields the storage ratio $K(m) = (u + v)/e$ in main-text Eq. (3). Enforcing $g + e + u + v = 1$ in the presence of stimulated emission $Gq$ gives the excited population

$$e = \frac{\Lambda}{r + k_{\mathrm{crt}}^S + k_{\mathrm{crt}}^T + Gq + \Lambda[1 + K(m)]}. \tag{S19}$$

Setting $e(q = 0) = \chi = \kappa/G$ gives the lasing threshold $\Lambda_{\mathrm{th}}(m)$ in main-text Eq. (3). Above threshold, the gain clamps at $e = \chi$, and solving Eq. (S19) for $q$ gives the bright branch

$$q = \frac{\Lambda[1 - \chi(1 + K)]/\chi - (r + k_{\mathrm{crt}}^{S} + k_{\mathrm{crt}}^{T})}{G} \tag{S20}$$

whenever its numerator is positive, and $q = 0$ otherwise. A finite positive threshold requires $1 - \chi(1 + K) > 0$. Differentiating $K(m)$ gives

$$\frac{dK}{dm} = \frac{(k_{\mathrm{rec}}^{S} - k_{\mathrm{rec}}^{T})(k_{\mathrm{crt}}^{S} k_{\mathrm{rec}}^{T} - k_{\mathrm{crt}}^{T} k_{\mathrm{rec}}^{S})}{[k_{\mathrm{rec}}^{S} k_{\mathrm{rec}}^{T} + (k_{\mathrm{rec}}^{S} + k_{\mathrm{rec}}^{T})m]^2}. \tag{S21}$$

For $k_{\mathrm{rec}}^{S} > k_{\mathrm{rec}}^{T}$, microwave mixing reduces $K(m)$ and lowers the lasing threshold whenever

$$\frac{k_{\mathrm{crt}}^{T}}{k_{\mathrm{crt}}^{S}} > \frac{k_{\mathrm{rec}}^{T}}{k_{\mathrm{rec}}^{S}}, \qquad \text{or equivalently} \qquad \frac{k_{\mathrm{crt}}^{T}}{k_{\mathrm{rec}}^{T}} > \frac{k_{\mathrm{crt}}^{S}}{k_{\mathrm{rec}}^{S}}. \tag{S22}$$

Following Robertson et al. [5], zero and one correspond to fully selective and unselective branching ratios $k_{\mathrm{crt}}^{T}/k_{\mathrm{crt}}^{S}$ and $k_{\mathrm{rec}}^{T}/k_{\mathrm{rec}}^{S}$. In the limits of zero mixing and fast mixing, the storage ratio reduces to

$$K(0) = \frac{k_{\mathrm{crt}}^{S}}{k_{\mathrm{rec}}^{S}} + \frac{k_{\mathrm{crt}}^{T}}{k_{\mathrm{rec}}^{T}}, \tag{S23a}$$

$$K(\infty) = \frac{2(k_{\mathrm{crt}}^{S} + k_{\mathrm{crt}}^{T})}{k_{\mathrm{rec}}^{S} + k_{\mathrm{rec}}^{T}}. \tag{S23b}$$

For the selective reference class, $K_{\mathrm{off}} = 18.83$ and $K(\infty) = 8.73$. The two sign factors $(k_{\mathrm{rec}}^{S} - k_{\mathrm{rec}}^{T})$ and $(k_{\mathrm{crt}}^{S} k_{\mathrm{rec}}^{T} - k_{\mathrm{crt}}^{T} k_{\mathrm{rec}}^{S})$ in Eq. (S21) reproduce the lifetime and selectivity conditions in SI Sec. V and Fig. S12 of Robertson et al. [5]. Numerical checks with $k_{\mathrm{rec}}^{S} = k_{\mathrm{rec}}^{T}$ or $k_{\mathrm{crt}}^{S} k_{\mathrm{rec}}^{T} = k_{\mathrm{crt}}^{T} k_{\mathrm{rec}}^{S}$ confirm zero magnetic response, while reversing the selectivity inequality makes resonant mixing raise the threshold instead.

## S1.5 Window and drive saturation

Writing $r_{\mathrm{tot}} = r + k_{\mathrm{crt}}^{S} + k_{\mathrm{crt}}^{T}$, the ratio of the resonant and off-resonant thresholds from main-text Eq. (3) is

$$\frac{\Lambda_{\mathrm{th,on}}}{\Lambda_{\mathrm{th,off}}} = \frac{1 - \chi(1 + K_{\mathrm{off}})}{1 - \chi(1 + K_{\mathrm{on}})}. \tag{S24}$$

Subtracting this ratio from one yields the fractional window $w$, and taking the difference $\Lambda_{\mathrm{th,off}} - \Lambda_{\mathrm{th,on}}$ gives the absolute threshold shift $\Delta\Lambda_{\mathrm{th}}$ in main-text Eq. (4), with $\Delta K = K_{\mathrm{off}} - K_{\mathrm{on}}$. For $k_{\mathrm{rec}}^{S} > k_{\mathrm{rec}}^{T}$, the shift is positive if $k_{\mathrm{crt}}^{T}/k_{\mathrm{crt}}^{S} > k_{\mathrm{rec}}^{T}/k_{\mathrm{rec}}^{S}$, negative for the reverse inequality and zero at equality. In the high-gain limit $\chi \to 0$, both $w \propto \chi$ and $\Delta\Lambda_{\mathrm{th}} \propto \chi^2$ vanish.

To isolate the drive dependence, we write $K(m)$ as the rational function

$$K(m) = \frac{k_0 + k_1 m}{k_2 + k_3 m}, \tag{S25}$$

with coefficients

$$k_0 = k_{\mathrm{crt}}^{S} k_{\mathrm{rec}}^{T} + k_{\mathrm{crt}}^{T} k_{\mathrm{rec}}^{S}, \tag{S26a}$$

$$k_1 = 2(k_{\mathrm{crt}}^{S} + k_{\mathrm{crt}}^{T}), \tag{S26b}$$

$$k_2 = k_{\mathrm{rec}}^{S} k_{\mathrm{rec}}^{T}, \tag{S26c}$$

$$k_3 = k_{\mathrm{rec}}^{S} + k_{\mathrm{rec}}^{T}. \tag{S26d}$$

Combining Eq. (S25) with the fast-mixing limit in Eq. (S23b) gives

$$
\begin{aligned}
K(m) - K(\infty) &= \frac{k_0 k_3 - k_1 k_2}{k_3(k_2 + k_3 m)}, \\
k_0 k_3 - k_1 k_2 &= (k_{\mathrm{rec}}^S - k_{\mathrm{rec}}^T)(k_{\mathrm{crt}}^T k_{\mathrm{rec}}^S - k_{\mathrm{crt}}^S k_{\mathrm{rec}}^T).
\end{aligned}
\tag{S27}
$$

Evaluating $\Delta K(k_{\mathrm{MW}}) = K(m_0) - K(m_0 + k_{\mathrm{MW}})$ with $m_0 = 1/(2T_1)$ gives the saturation form

$$
\begin{aligned}
\Delta K(k_{\mathrm{MW}}) &= \Delta K_{\mathrm{sat}} \frac{k_{\mathrm{MW}}}{k_{\mathrm{MW}} + k_{\mathrm{sat}}}, \\
\Delta K_{\mathrm{sat}} &= \frac{(k_{\mathrm{rec}}^S - k_{\mathrm{rec}}^T)(k_{\mathrm{crt}}^T k_{\mathrm{rec}}^S - k_{\mathrm{crt}}^S k_{\mathrm{rec}}^T)}{(k_{\mathrm{rec}}^S + k_{\mathrm{rec}}^T)^2 k_{\mathrm{sat}}}, \qquad k_{\mathrm{sat}} = m_0 + \frac{k_{\mathrm{rec}}^S k_{\mathrm{rec}}^T}{k_{\mathrm{rec}}^S + k_{\mathrm{rec}}^T}.
\end{aligned}
\tag{S28}
$$

The rate, drive and cavity terms remain coupled in $w$ because the denominator $1 - \chi(1 + K_{\mathrm{on}})$ also depends on $K_{\mathrm{on}}(k_{\mathrm{MW}})$.

A finite off-resonant threshold exists only for $\chi < \chi_{\mathrm{off}} = 1/(1 + K_{\mathrm{off}})$. As $\chi$ approaches $\chi_{\mathrm{off}}$, $w$ approaches unity while $\Lambda_{\mathrm{th,off}}$ diverges. For the selective class at $k_{\mathrm{MW}} = 10\,\mu\mathrm{s}^{-1}$, the resonant threshold rises from $7.0\,\mu\mathrm{s}^{-1}$ at $\chi = 0.01$ to $76\,\mu\mathrm{s}^{-1}$ at $\chi_{\mathrm{off}}$. For $\chi_{\mathrm{off}} \leq \chi < \chi_{\mathrm{on}} = 1/(1 + K_{\mathrm{on}})$, only the resonant state has a finite threshold, and for $\chi \geq \chi_{\mathrm{on}}$ both states stay dark at any finite pump. Widening $w$ by raising $\chi$ therefore requires higher pump power and moves operation closer to the hatched gain ceiling in main-text Fig. 3a.

Without cavity feedback, fluorescence is proportional to the excited fraction

$$
e = \frac{\Lambda}{r_{\mathrm{tot}} + \Lambda(1 + K)}. \tag{S29}
$$

Evaluated at the off-resonant laser threshold $\Lambda = \Lambda_{\mathrm{th,off}}$, the microwave-on and microwave-off populations give the fluorescence ratio and contrast

$$
\frac{e_{\mathrm{on}}}{e_{\mathrm{off}}} = \frac{1}{1 - \chi \Delta K}, \qquad C_{\mathrm{F}} = \frac{\chi \Delta K}{1 - \chi \Delta K}. \tag{S30}
$$

## S1.6 Inverse relations for cavity demand and pump

For any rate set that satisfies the threshold-lowering condition in Eq. (S21) and the positivity bound in Eq. (S13), the resonant drive $k_{\mathrm{MW}}$ fixes $K_{\mathrm{off}}$, $K_{\mathrm{on}}$ and $\Delta K$. Inverting main-text Eq. (4) for a target fractional window $0 < w_\star < 1$ gives the required cavity demand and threshold pumps directly:

$$
\chi_\star = \frac{w_\star}{\Delta K + w_\star(1 + K_{\mathrm{on}})}, \tag{S31}
$$

$$
\Lambda_{\mathrm{th,on}} = \frac{r_{\mathrm{tot}} w_\star}{\Delta K}, \qquad \Lambda_{\mathrm{th,off}} = \frac{r_{\mathrm{tot}} w_\star}{\Delta K(1 - w_\star)}, \tag{S32}
$$

where $r_{\mathrm{tot}} = r + k_{\mathrm{crt}}^S + k_{\mathrm{crt}}^T$ and $\Delta K > 0$. With $D_\star = \Delta K + w_\star(1 + K_{\mathrm{on}})$, the gain denominators are $\Delta K / D_\star$ and $\Delta K(1 - w_\star)/D_\star$; both are positive, guaranteeing $\chi_\star < \chi_{\mathrm{off}}$ and two finite thresholds, with $\Lambda_{\mathrm{th,off}}$ diverging as $w_\star \to 1$.

An operating pump inside the switching window satisfies

$$
\Lambda_{\mathrm{th,on}} < \Lambda_{\mathrm{op}} < \Lambda_{\mathrm{th,off}}. \tag{S33}
$$

Given a maximum pump rate $\Lambda_{\mathrm{max}}$, resonant lasing is accessible whenever $\Lambda_{\mathrm{max}} > \Lambda_{\mathrm{th,on}}$, and both thresholds are accessible for $\Lambda_{\mathrm{max}} > \Lambda_{\mathrm{th,off}}$. Section S4 translates $\chi_\star$ into emitter density, overlap and loaded quality factor, and Sec. S3.1 extends the threshold condition to distributed ensembles.

## S1.7 Window versus fluorescence contrast

The fractional window $w$ measures threshold separation, whereas the fluorescence contrast $C_{\mathrm{F}} = (F_{\mathrm{on}} - F_{\mathrm{off}})/F_{\mathrm{off}}$ measures the intensity change at a fixed pump. For a single positive-contrast class at $0 < \chi < \chi_{\mathrm{off}}$, comparing $w$ with cavity-free fluorescence evaluated at $\Lambda_{\mathrm{th,off}}$ gives

$$C_{\mathrm{F}} = \frac{\chi \Delta K}{1 - \chi \Delta K}, \qquad \frac{w}{C_{\mathrm{F}}} - 1 = \frac{\chi(1 + K_{\mathrm{on}} - \Delta K)}{1 - \chi(1 + K_{\mathrm{on}})}. \tag{S34}$$

Thus $w \geq C_{\mathrm{F}}$ holds only when $\Delta K \leq 1 + K_{\mathrm{on}}$. As a counterexample, setting $k_{\mathrm{crt}}^{S} = 80$, $k_{\mathrm{crt}}^{T} = 40$, $k_{\mathrm{rec}}^{S} = 25$ and $k_{\mathrm{rec}}^{T} = 0.25\,\mu\mathrm{s}^{-1}$, together with $r = 500\,\mu\mathrm{s}^{-1}$, $T_1 = 6\,\mu\mathrm{s}$, $k_{\mathrm{MW}} = 10\,\mu\mathrm{s}^{-1}$ and $\chi = 5 \times 10^{-4}$, gives $w = 5.60\%$ but $C_{\mathrm{F}} = 5.89\%$. This parameter set satisfies the coherence positivity floor at $\Gamma = 1/T_2$; explicit-coherence checks confirm both thresholds, population conservation and density-matrix positivity, as well as the main 9.25% window and the limit $w/C_{\mathrm{F}} \to 1$ at small $\chi$.

# S2 Parameter sources and rate-control validation

## S2.1 Reference parameters

Main-text Table 1 summarises the selective-class reference inputs, and Table S1 records their provenance and status. Following Robertson et al. [5], $u = ST_0$ and $v = T_{\pm}$ denote the antiparallel and parallel pair configurations. Their SI Fig. S12 supplies $k_{\mathrm{crt}}^{S} = 8 \times 10^{7}\ \mathrm{s}^{-1}$ and $k_{\mathrm{rec}}^{S} = 2.5 \times 10^{7}\ \mathrm{s}^{-1}$, with formation ratio 0.5 and return ratio 0.1.

## S2.2 Same-rate drive control

At fixed resonant mixing $k_{\mathrm{MW}}(0)$, changing the homogeneous width $\Gamma$ rescales the required Rabi frequency and field axis while leaving the resonant thresholds and pump windows unchanged. Table S2 lists the weak and main drives under the echo-based linewidth convention, holding all formation, return, cavity and relaxation rates fixed; at the main-text 49 MHz width, $k_{\mathrm{MW}}(0) = 10\,\mu\mathrm{s}^{-1}$ corresponds instead to $f_R = 8.83$ MHz.

For the narrow-line main drive, the midpoint pump is $7.376\,\mu\mathrm{s}^{-1}$, the resonant output is $q = 0.158$ and the bright-branch edge lies at $|B| = 252.865\,\mu\mathrm{T}$, with the half-boundary point in Sec. S5.2 sitting at half this field. All single-class steady states conserve population, have positive semidefinite density matrices and are locally stable. Both drives share the same pure-dephasing rate of $4.685\,\mu\mathrm{s}^{-1}$ and differ in Rabi frequency by a factor of 7.41.

## S2.3 Fixed-total branching control

Table S3 isolates the effect of formation branching while holding the total formation rate of $3.33\,\mu\mathrm{s}^{-1}$, total return rate of $3.30\,\mu\mathrm{s}^{-1}$, return ratio of 0.10, $T_1$, $\Gamma$, $G$, $\kappa$ and weak drive fixed. The branching ratios follow Robertson et al. [5], while the absolute rates are chosen to keep the totals equal across both rows, at a pure-dephasing rate of $16.785\,\mu\mathrm{s}^{-1}$.

Shifting branching toward the slowly returning configuration widens the window 30-fold without increasing the total formation rate. This control separates branching selectivity from differences in absolute rate scale between the selective class and the distributed ensemble.

Table S1: Parameter sources and shared conditions for the main spin-pair comparison. The Status column distinguishes literature inputs from assumed coherence, cavity and field-conversion values. The main-text reference and narrow-line SI examples use different kernel widths as indicated.

| Quantity | Value | Status |
| --- | --- | --- |
| $(k_{\mathrm{crt}}^S, k_{\mathrm{crt}}^T, k_{\mathrm{rec}}^S, k_{\mathrm{rec}}^T)$ ($\mu\mathrm{s}^{-1}$) | $(80, 40, 25, 2.5)$ | [5], SI Fig. S12, at ratios 0.5/0.1 |
| $r$ and $T_1$ | $500\,\mu\mathrm{s}^{-1}$; $6\,\mu\mathrm{s}$ | Inputs to the model of Robertson et al. [5]; $T_1$ is an assumption |
| Main $k_{\mathrm{MW}}(0)$ | $10\,\mu\mathrm{s}^{-1}$ | Resonant mixing of Robertson et al. [5] |
| Control $k_{\mathrm{MW}}(0)$ | $0.182\,\mu\mathrm{s}^{-1}$ | Same-rate weak drive |
| Main-text kernel width | $\Gamma/\pi = 49$ MHz | Common reference for main-text field axes and counting control; adopted from film fluorescence linewidth [14] |
| Main-text $f_R$ | 8.83 MHz at $k_{\mathrm{MW}}(0) = 10\,\mu\mathrm{s}^{-1}$ | Conversion using the 49 MHz reference kernel |
| Echo-based $\Gamma$ | $18.519\,\mu\mathrm{s}^{-1} = 1/T_2$ | Hahn-echo $T_2 = 54(4)$ ns [5]; illustrative 5.9 MHz scale used in the narrow-line SI examples |
| Echo-based $f_R$, main/control | 3.063/0.413 MHz | Conversion for the echo-based narrow-line examples |
| $(G, \kappa)$ ($\mu\mathrm{s}^{-1}$) | $(200, 2)$ | Assumed effective sideband gain and photon loss; at unit overlap these imply $\sigma\rho \approx 0.015\ \mathrm{cm}^{-1}$, slightly below Table S5, with a 0.5 $\mu$s photon lifetime and $Q_L \approx 1.5 \times 10^9$ at 630 nm |
| $N$, $\epsilon$ | $1.27 \times 10^{12}$, 0.1 | Illustrative optically coupled spin-active count and detection fraction. Count rates scale as $N\epsilon$ and counting sensitivities as $(N\epsilon)^{-1/2}$; windows and per-photon resolutions are independent of both |
| $c_B$ | $1/5.68\ \mathrm{rad}\,\mu\mathrm{s}^{-1}\mu\mathrm{T}^{-1}$ | Assumed local slope about microwave resonance |

Table S2: Same-rate drive comparison for $(k_{\mathrm{crt}}^S, k_{\mathrm{crt}}^T, k_{\mathrm{rec}}^S, k_{\mathrm{rec}}^T) = (80, 40, 25, 2.5)\,\mu\mathrm{s}^{-1}$, $T_1 = 6\,\mu\mathrm{s}$, $\Gamma = 18.519\,\mu\mathrm{s}^{-1}$, $r = 500\,\mu\mathrm{s}^{-1}$, $G = 200\,\mu\mathrm{s}^{-1}$ and $\kappa = 2\,\mu\mathrm{s}^{-1}$. $f_R$ is in MHz; $k_{\mathrm{MW}}(0)$ and thresholds are in $\mu\mathrm{s}^{-1}$. The window is $100(\Lambda_{\mathrm{th,off}} - \Lambda_{\mathrm{th,on}})/\Lambda_{\mathrm{th,off}}$.

| Drive | $f_R$ | $k_{\mathrm{MW}}(0)$ | $\Lambda_{\mathrm{th,off}}$ | $\Lambda_{\mathrm{th,on}}$ | Window (%) |
| --- | ---: | ---: | ---: | ---: | ---: |
| Weak drive | 0.413 | 0.182 | 7.734 | 7.664 | 0.90 |
| Literature mixing | 3.063 | 10.000 | 7.734 | 7.018 | 9.25 |

Table S3: Fixed-total branching control used in main-text Fig. 3b. Rates and thresholds are in $\mu\mathrm{s}^{-1}$. The echo-based $f_R = 0.413$ MHz corresponds to $k_{\mathrm{MW}}(0) = 0.182\,\mu\mathrm{s}^{-1}$. Each window is normalised to its own off-resonant threshold.

| Case | $k^S_{\mathrm{crt}}$ | $k^T_{\mathrm{crt}}$ | $k^S_{\mathrm{rec}}$ | $k^T_{\mathrm{rec}}$ | $\Lambda_{\mathrm{th,off}}$ | $\Lambda_{\mathrm{th,on}}$ | Window (%) |
| --- | ---: | ---: | ---: | ---: | ---: | ---: | ---: |
| Near-balanced | 3 | 0.33 | 3 | 0.30 | 5.193 | 5.192 | 0.02 |
| Changed branching | 2.22 | 1.11 | 3 | 0.30 | 5.291 | 5.256 | 0.66 |

# S3 Ensemble response and calibration

## S3.1 Rate distributions and common-mode gain

The distributed ensemble in SI Sec. IV of Robertson et al. [5] maps to our notation through $r = k_r$, $\Lambda = k_p$ and resonant mixing $k_{\mathrm{MW}}(0)$, with the same formation and recombination symbols $k^S_{\mathrm{crt}}$, $k^T_{\mathrm{crt}}$, $k^S_{\mathrm{rec}}$ and $k^T_{\mathrm{rec}}$ used in main-text Sec. 2. Its formation rate $k^S_{\mathrm{crt}}$ is logarithmically spaced from $5 \times 10^4$ to $2 \times 10^7$ $\mathrm{s}^{-1}$, correlated with $k^S_{\mathrm{rec}}$ logarithmically spaced from $3 \times 10^2$ to $3 \times 10^7$ $\mathrm{s}^{-1}$. The remaining parameters are $k^T_{\mathrm{crt}}/k^S_{\mathrm{crt}} = 0.11$, $k^T_{\mathrm{rec}}/k^S_{\mathrm{rec}} = 0.10$, $r = 500\,\mu\mathrm{s}^{-1}$, $T_1 = 6\,\mu\mathrm{s}$ and $k_{\mathrm{MW}} = 10\,\mu\mathrm{s}^{-1}$, with equal weights $p_j$ assigned to $N_c$ classes. The combined selectivity ratio $(k^T_{\mathrm{rec}}/k^S_{\mathrm{rec}})/(k^T_{\mathrm{crt}}/k^S_{\mathrm{crt}})$ is about 0.91 for this ensemble, compared with 0.20 for the selective class in Sec. S2.

Under equal optical weights in a shared cavity mode, the ensemble threshold obeys

$$\sum_j p_j\, e_j(\Lambda, m) = \chi. \tag{S35}$$

The microwave-off state reaches threshold only below the gain ceiling

$$\chi < \chi_{\mathrm{off}} = \sum_j \frac{p_j}{1 + K_{\mathrm{off},j}}. \tag{S36}$$

Between $N_c = 400$ and 1600, the computed window changes by only $5 \times 10^{-4}$, and a $N_c = 40$ ensemble matches the summed explicit-coherence gain populations to $6 \times 10^{-14}$. Spin-inactive emitters enter as an extra class with $K = 0$: for an inactive fraction $\phi$, the active classes carry weights $p_j = (1 - \phi)/N_c$ and the inactive class carries weight $\phi$, so total weight stays unity and the spin-active emitter count is $(1 - \phi)N$. At $\Lambda = 400\,\mu\mathrm{s}^{-1}$, the ensemble gives a fluorescence contrast of 1.37%, or 0.84% with 10% inactive emitters, above the 0.2-0.5% contrasts measured in films at high intensity [14, 15], as noted by Robertson et al. [5].

At $k_{\mathrm{MW}} = 10\,\mu\mathrm{s}^{-1}$, the ensemble window reaches 1% at $\chi = 0.037$ and 10% at $\chi = 0.084$, with resonant threshold pumps of about 53 and $610\,\mu\mathrm{s}^{-1}$, corresponding to 1.6 and 18 $\mathrm{kW\,cm^{-2}}$. The larger pump lies above the 12 $\mathrm{kW\,cm^{-2}}$ range of the ensemble fit [5], and $\chi = 0.084$ sits about 15% below $\chi_{\mathrm{off}}$. Because comparing the ensemble with the selective class mixes rate scale, heterogeneity and selectivity, the fixed-total test in Sec. S2.3 isolates branching on its own.

## S3.2 Linewidth and contrast calibration

Inhomogeneous broadening reduces the fraction of spin pairs mixed at a single microwave frequency. To calibrate against measured films, we convolve a Lorentzian distribution of resonance offsets with the homogeneous $\Gamma = 1/T_2$ kernel to obtain a 49 MHz total

Table S4: Joint linewidth and contrast calibration. Both rows use a 49 MHz broadened line, $k_{\mathrm{MW}}(0) = 10\,\mu\mathrm{s}^{-1}$ and the measured 0.30% film fluorescence contrast at $\Lambda = 170\,\mu\mathrm{s}^{-1}$. The inactive fraction is a number fraction of all optically coupled emitters.

| Rate model | Required inactive fraction | Pump window at $\chi = 0.01$ |
| --- | --- | --- |
| Selective class | 85% | 0.16% |
| Distributed ensemble | 8.2% | 0.052% |

FWHM, keeping resonant $k_{\mathrm{MW}}(0) = 10\,\mu\mathrm{s}^{-1}$ for each class and driving at line centre. Thresholds follow from integrating the excited populations over resonance offset and solving $\sum_j p_j e_j = \chi$. This inhomogeneous model differs from assigning the full 49 MHz width to each homogeneous emitter as in the main-text reference.

At $\chi = 0.01$, inhomogeneous broadening alone lowers the selective-class window from 9.25% to 2.4% and the distributed-ensemble window to 0.065%. At the film pump $\Lambda = 170\,\mu\mathrm{s}^{-1}$, the corresponding fluorescence contrasts drop from 53% to 10.8% and from 1.03% to 0.41%. Fitting the inactive fraction so that each broadened model reproduces the measured 0.30% film contrast yields Table S4.

An inactive class with $K = 0$ supplies field-independent background gain and is fitted jointly with the linewidth. Without resonance broadening, a 37% inactive fraction matches the ensemble's 0.30% contrast and yields a 0.054% window; adding the 49 MHz spread at that fixed inactive fraction lowers contrast to 0.12% and the window to 0.026%. Fitting both linewidth and contrast together determines the inactive fraction for each rate model. Because inactive emitters have no shelving losses, they emit brighter fluorescence at fixed pump and lower the full-excitation gain inferred from a fixed PL count. Class-dependent spectra or dipole orientations generalise the gain sum to wavelength- and polarisation-weighted coupling. The calibration in Table S4 approximates the observed linewidth by the sum of the kernel and distribution widths. Microwave saturation also broadens the fluorescence response, so this sum is not exactly the output linewidth. Matching the output fluorescence FWHM directly to 49 MHz instead gives inactive fractions of 87% and 21%, while the pump windows remain 0.160% and 0.055%. The main-text range of 0.05-0.16% is therefore unchanged.

## S3.3 Ensemble switching and optical requirements

Figure S1 shows the ensemble switching window and its corresponding resonator requirement. We evaluate 160 logarithmically spaced values of $\chi$ from $10^{-4}$ to $0.995\chi_{\mathrm{off}}$ and find the thresholds by bisection in $\log \Lambda$. As $\chi$ approaches $\chi_{\mathrm{off}}$, the off-resonant threshold rises steeply. Panel (b) converts these demands into loaded $Q_L$ using Sec. S4.3.

# S4 Gain, density and resonator requirements

## S4.1 Gain coefficient inputs

Table S5 lists the inputs entering the full-excitation sideband gain estimate,

$$\sigma\rho = \frac{\lambda^2 f}{8\pi n_r^2 \Delta\nu} \frac{P_V}{\langle e \rangle}, \qquad P_V = \frac{\text{detected PL per volume}}{\eta_c}, \tag{S37}$$

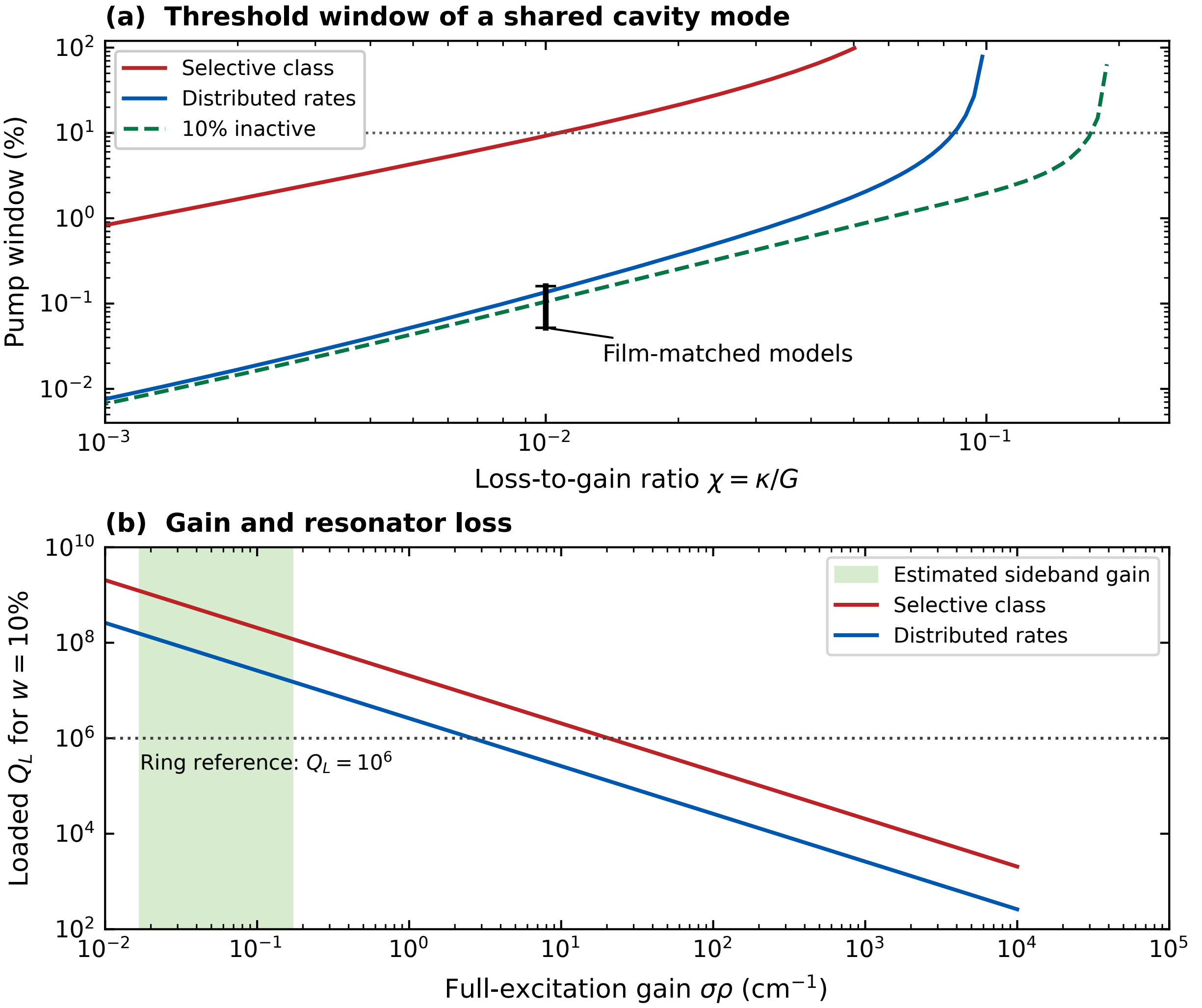


Figure S1: Ensemble gain and optical confinement. (a) Pump window $w$ versus cavity demand $\chi$ at $k_{\mathrm{MW}} = 10\,\mu\mathrm{s}^{-1}$ for the selective class and for an ensemble with distributed rates, with and without a 10% spin-inactive fraction. The vertical segment at $\chi = 0.01$ marks the 0.05-0.16% range of models matched to the film linewidth and contrast, and the dotted line marks the 10% window used in panel (b). (b) Loaded $Q_L$ required for a 10% window versus the full-excitation gain coefficient $\sigma\rho$ at 630 nm for the selective class and the distributed-rate ensemble, with group index 2.2 and unit modal overlap. Shading marks the conditional sideband estimate $\sigma\rho = 0.017$-$0.17\ \mathrm{cm}^{-1}$, and the dotted line marks the engineering reference $Q_L = 10^6$.

where $\lambda$ is the laser wavelength, $f$ is the fraction of emission in the gain band of width $\Delta\nu$, $n_r$ is the refractive index, $\eta_c$ is the collection efficiency, $P_V$ is the emitted photon rate per unit volume, and $\langle e \rangle$ is the mean excited population from the rate model. Here $\rho = \sum_j \rho_j$ is the total density of optically coupled emitters, including spin-inactive centres when present, with $p_j = \rho_j/\rho$ under uniform spatial overlap. The radiative rate $k_{\mathrm{rad}}$, and thus quantum efficiency, cancels when the same population and emission spectrum supply both the measured PL and the sideband gain; heterogeneous classes replace these terms with $\sum_j \rho_j k_{\mathrm{rad},j} e_j$ and $\sum_j \rho_j \sigma_j$. The ratio $f/\Delta\nu$ approximates the peak emission spectral density [16–18], $\eta_c$ includes optical transmission and detector efficiency, and modal gain adds the overlap factor $\Gamma_{\mathrm{ov}}$.

Table S5: Inputs of the gain estimate for carbon-related spin pairs in hexagonal boron nitride. ZPL, zero-phonon line; LA and LO, longitudinal-acoustic and longitudinal-optical phonon sidebands.

| Quantity | Value | Source |
| --- | --- | --- |
| Detected PL per thickness | $3.83 \times 10^8$ $s^{-1}\,nm^{-1}$ over $25 \times 25\,\mu m^2$, MOCVD-D 90 nm film | [14], Table 1 |
| Contrast, linewidth | 0.30%, 49 MHz in film | [14], Table 1 |
| Pump intensity | 0.1 $mW\,\mu m^{-2}$ peak, 0.05 $mW\,\mu m^{-2}$ $1/e^2$ average, i.e. $\Lambda = 170\,\mu s^{-1}$ | [5, 14] |
| $\langle e \rangle$ at that pump | 0.061 | literature ensemble, this work |
| Collection efficiency $\eta_c$ | 0.5-5% | assumption, compared with 0.6% confocal in [5] |
| Wavelength, index | 630 nm LO sideband, 600 nm bounds; $n_r = 2.2$, $n_{\parallel} \approx 2.14$-$2.22$ | [19, 20] |
| Band fraction and width | LO sideband $f = 0.06$, 30 nm | ZPL/LA/LO fractions 57/37/6% for the source emitter [21] |
| Quantum efficiency | 6-12% to 87%, cancels | 6-12% compiled in [22]; 87% in [23] |

To form an order-of-magnitude estimate, we combine the PL of the MOCVD-D film, grown by metal-organic chemical vapour deposition, with the ensemble population model of Robertson et al. [5] and the LO sideband fraction of a narrow emitter, assuming these inputs transfer across samples, as listed in Table S5. Converting the $1/e^2$-average pump intensity, equal to half the quoted Gaussian peak intensity, with $\eta_L = 3.4 \times 10^4\ \mathrm{s^{-1}\,W^{-1}\,cm^2}$ gives $\Lambda = 170\,\mu s^{-1}$; averaging $\langle e \rangle$ over the Gaussian beam profile raises the inferred $\sigma\rho$ by a further 12%. Varying $\eta_c$ from 0.5% to 5% while holding spectral fraction, bandwidth and class weights fixed gives the conditional interval $\sigma\rho = 0.017$-$0.17\ \mathrm{cm^{-1}}$.

## S4.2 Sideband and reabsorption assumptions

The 630 nm laser transition lies on the longitudinal-optical (LO) phonon sideband. Its lower vibronic level sits about 176 meV above $|g, 0\rangle$ [24, 25], giving a room-temperature thermal occupation of $10^{-3}$. Assuming rapid phonon relaxation back to $|g, 0\rangle$ under stimulated emission [26], lower-level occupation and reabsorption stay negligible, and Table S5 counts only the LO sideband weight.

## S4.3 Gain path and loaded quality factor

For a linear cavity of one-way gain length $L$ and round-trip path $2L$, unit modal overlap and small round-trip loss $T_{\mathrm{rt}}$, the cavity demand is

$$\chi = \frac{T_{\mathrm{rt}}}{2\sigma\rho L}. \tag{S38}$$

At $T_{\mathrm{rt}} = 10^{-3}$, a single pass through a 90 nm film gives $\chi \gtrsim 320$, far above the lasing ceiling. With $G = \Gamma_{\mathrm{ov}}(c/n_g)\sigma\rho$ and $\kappa = \chi G$, the loaded quality factor is independent of cavity

length,

$$Q_L = \frac{\omega}{\kappa} = \frac{2\pi n_g}{\lambda\chi\Gamma_{\text{ov}}\sigma\rho}, \tag{S39}$$

where we approximate the group index by $n_g \simeq n_r = 2.2$. For a travelling-wave ring of circumference $L_{\text{rt}} = 2L$,

$$L_{\text{rt}} = 2L, \qquad \chi = \frac{T_{\text{rt}}}{\sigma\rho L_{\text{rt}}}, \qquad T_{\text{rt}} = 2\chi\sigma\rho L. \tag{S40}$$

A 10% pump window requires $\chi = 0.084$ for the distributed ensemble and $\chi = 1.07 \times 10^{-2}$ for the selective class. At $T_{\text{rt}} = 10^{-3}$ and $\sigma\rho = 0.017\text{-}0.17\ \text{cm}^{-1}$, the corresponding one-way lengths are 0.34-3.4 mm and 2.7-27 mm, with ring circumferences equal to $2L$. At unit overlap and 630 nm, a 10% window demands $Q_L \approx 1.2 \times 10^8\text{-}1.2 \times 10^9$ for the selective class, corresponding to a distributed loss of 0.08-0.8 dB/m, and $Q_L \approx 1.5 \times 10^7\text{-}1.5 \times 10^8$ for the ensemble. Any overlap $\Gamma_{\text{ov}} < 1$ increases both the path length and $Q_L$ by $1/\Gamma_{\text{ov}}$. These estimates exclude extra scattering or parasitic absorption [19, 20]. Although the selective class has a larger kinetic window at fixed $\chi$, reaching a 10% window at smaller $\chi$ calls for more modal gain per unit loss and hence a higher $Q_L$ or longer path.

## S4.4 From gain rate to emitter density

Let $\rho_{630}$ denote the volume density of emitters supplying gain to the cavity wavelength, with effective modal overlap $\Gamma_{\text{ov}}$ including longitudinal coverage. Passive absorption and scattering enter through the loaded loss $\kappa$, while lower-state reabsorption on the LO sideband is neglected. Multiplying the small-signal modal power gain per unit length, $e\Gamma_{\text{ov}}\sigma_{630}\rho_{630}$, by the group velocity $v_g = c/n_g$ yields the photon-number gain rate:

$$G = v_g\Gamma_{\text{ov}}\sigma_{630}\rho_{630}, \qquad \kappa = \frac{2\pi c}{\lambda Q_L}, \qquad \rho_{630} = \frac{2\pi n_g}{\lambda Q_L\chi\Gamma_{\text{ov}}\sigma_{630}}. \tag{S41}$$

For the reference rate $G = 200\,\mu\text{s}^{-1} = 2.00 \times 10^8\ \text{s}^{-1}$ and $n_g = 2.2$,

$$v_g = 1.36 \times 10^{10}\,\text{cm/s}, \qquad \frac{G}{v_g} = 1.468 \times 10^{-2}\,\text{cm}^{-1}. \tag{S42}$$

Khatri et al. [27] measured stimulated-depletion cross-sections for ten individual hBN colour centres under green pumping and red depletion, finding a mean of $(5.5 \pm 3.2) \times 10^{-17}\ \text{cm}^2$, which they report as a lower limit because the depletion power was measured before the objective lens. Using this central value as an optical proxy at $\lambda = 630$ nm gives the following benchmarks:

| Specified condition | $G$ ($\mu\text{s}^{-1}$) | $G/v_g$ ($\text{cm}^{-1}$) | $\Gamma_{\text{ov}}\rho_{630}$ ($\text{cm}^{-3}$) |
| :--- | ---: | ---: | ---: |
| Model $G$, $\kappa = 2\,\mu\text{s}^{-1}$ | 200 | $1.468 \times 10^{-2}$ | $2.67 \times 10^{14}$ |
| $Q_L = 10^6$, $\chi = 0.01$ | $2.99 \times 10^5$ | 21.94 | $3.99 \times 10^{17}$ |

In the second row, $\kappa = 2.99 \times 10^3\,\mu\text{s}^{-1}$, or $\kappa/v_g = 2.194 \times 10^{-1}\ \text{cm}^{-1}$, so an excited fraction of 0.01 explains the hundredfold ratio between cavity loss and full-excitation gain. Reaching any finite resonant threshold for the selective class requires $\chi < 1/(1 + K_{\text{on}}) = 8.58 \times 10^{-2}$, or $\Gamma_{\text{ov}}\rho_{630} > 4.65 \times 10^{16}\ \text{cm}^{-3}$ at $Q_L = 10^6$. For a uniform active volume $V_{\text{act}}$, the coupled emitter count is $N = \rho_{630}V_{\text{act}}$. The loaded $Q_L$ includes active-layer losses, whereas Smith et al. [28] report a passive bare-ring value. In main-text Sec. 4.3, the two- to fivefold density scenario holds $\sigma_{630}$ and the contributing rate class fixed while raising $\rho_{630}$.

## S4.5 Ring design at a specified pump

Main-text Fig. 4 maps the switching band at fixed pump, whereas Fig. S1b fixes the fractional window. At $q = 0$, the unsaturated excited fraction is

$$e^0(k_{\mathrm{MW}}) = \left[\frac{r_{\mathrm{tot}}}{\Lambda} + 1 + K\left(k_{\mathrm{MW}} + \frac{1}{2T_1}\right)\right]^{-1}, \qquad r_{\mathrm{tot}} = 620\,\mu\mathrm{s}^{-1}. \tag{S43}$$

At $\Lambda = 40\,\mu\mathrm{s}^{-1}$ and $k_{\mathrm{MW}}(0) = 10\,\mu\mathrm{s}^{-1}$, the off-resonant and resonant unsaturated populations are $2.83 \times 10^{-2}$ and $3.68 \times 10^{-2}$. Defining

$$\chi = \frac{C}{X}, \qquad C = \frac{2\pi n_g}{\lambda\sigma_{630}}, \qquad X = Q_L\Gamma_{\mathrm{ov}}\rho_{630} \tag{S44}$$

places the spin-selective lasing band between

$$\frac{C}{e^0_{\mathrm{on}}} < X < \frac{C}{e^0_{\mathrm{off}}}, \tag{S45}$$

where strict inequalities ensure finite resonant output and a dark off-resonant state. At $\sigma_{630} = 5.5 \times 10^{-17}$ $\mathrm{cm}^2$, the required unweighted densities are:

| Loaded $Q_L$ | Effective overlap | Required material density $\rho_{630}$ ($\mathrm{cm}^{-3}$) |
| ---: | ---: | :--- |
| $10^6$ | 0.20 | $(5.42\text{-}7.05) \times 10^{17}$ |
| $10^7$ | 0.20 | $(5.42\text{-}7.05) \times 10^{16}$ |
| $3 \times 10^7$ | 0.30 | $(1.20\text{-}1.57) \times 10^{16}$ |

Points A and B in main-text Fig. 4 use $\rho_{630} = 6.0 \times 10^{16}$ and $1.33 \times 10^{16}$ $\mathrm{cm}^{-3}$, assigning the selective class to all gain-active emitters; adding spin-inactive gain shifts the thresholds and dilutes the magnetic slope. For context, Das et al. [29] calculated a mode-energy overlap of 0.11 for the fundamental TM-like mode in a 100 nm hBN film on a silica microdisk near 950 nm, alongside a measured loaded $Q = 6.7 \times 10^4$. Our 630 nm design treats overlaps of 20-30% and high loaded $Q_L$ as joint inputs, and every density boundary scales inversely with $\sigma_{630}$.

## S4.6 Geometry and readout scaling

In the planar resonator geometry, film thickness, emitter depth and any spacer set the vertical stand-off from a magnetic sample, while mode profile, pump footprint and emitter distribution weight the signal laterally. A single ring measures a spatially averaged magnetic field over its active region, so active width and stand-off are distinct from lateral imaging resolution.

Near the operating bias, the detuning and small frequency shift obey

$$\delta \simeq c_B(B_0 + B_s), \qquad \delta\omega_s = \nabla_{\boldsymbol{B}}\omega_s \cdot \delta\boldsymbol{B}. \tag{S46}$$

This local projection provides the linear response in Sec. S5.3, under the assumed Zeeman response. Predicting sensitivity as the device rotates would require the angular dependence of the spin Hamiltonian, microwave coupling and optical weights. Optical polarisation, dielectric anisotropy and emitter dipoles enter the single-mode model through effective $n_g$, $\Gamma_{\mathrm{ov}}$ and $\sigma_{630}$ [19].

On the bright branch, Eq. (S20) gives

$$q = \frac{\Lambda}{\kappa}\Big[1 - \chi(1+K)\Big] - \frac{r_{\text{tot}}}{G}, \qquad R = \epsilon N\Big\{\Lambda[1 - \chi(1+K)] - \chi r_{\text{tot}}\Big\}. \tag{S47}$$

Differentiating with respect to field at fixed optical parameters and pump gives the stationary magnetic slope

$$R_B = -\epsilon N \Lambda \chi\, K_B, \qquad K_B = \frac{dK}{dm}\frac{\partial k_{\text{MW}}}{\partial \delta} c_B, \qquad \frac{\partial k_{\text{MW}}}{\partial \delta} = -\frac{4\Omega^2 \Gamma \delta}{(\Gamma^2 + \delta^2)^2}, \tag{S48}$$

with rates in $\text{s}^{-1}$ and $c_B$ in $\text{rad}\,\text{s}^{-1}\,\text{T}^{-1}$. Here formation and return kinetics set $dK/dm$, microwave drive and bias set $\partial k_{\text{MW}}/\partial\delta$, and cavity demand sets $\chi$.

Holding intensive dynamics, overlap, loaded loss and detection fraction fixed, increasing a uniformly coupled active volume scales $N$, $R$ and $R_B$ linearly, so the ideal counting sensitivity improves as $N^{-1/2}$. With detector quantum efficiency $\eta_d$ and out-coupling loss rate $\kappa_{\text{out}}$, the detection fraction is $\epsilon = \eta_d \kappa_{\text{out}}/\kappa$, linking photon collection directly to loaded $Q_L$. At finite frequency, the linear transfer function and correlated intrinsic noise in Sec. S5.3 replace the stationary slope and Poisson benchmark.

# S5 Counting comparison and noise conditions

## S5.1 Same-condition counting benchmark

For a stationary Poisson count stream with mean rate $R$, the count-rate estimate over integration time $t$ has variance $R/t$. Linearising about a smooth bright operating point with slope $R_B = \partial R/\partial B$ gives the minimum resolvable field and ideal counting sensitivity [3, 30],

$$\delta B_{\text{min}}(t) = \frac{\sqrt{R/t}}{|R_B|}, \qquad \eta_{\text{count}} = \delta B_{\text{min}}\sqrt{t} = \frac{\sqrt{R}}{|R_B|}. \tag{S49}$$

This benchmark assumes a known reference level, a stationary signal, unit signal-to-noise ratio and ideal detection without background or dead time. With two-sided white Poisson count-rate PSD $S_R = R$, the equivalent one-sided PSD is $2R$ and its amplitude spectral density is larger by $\sqrt{2}$. All spectral results in this work follow the two-sided convention, in $\text{T}/\sqrt{\text{Hz}}$.

For the laser, the ideal resolution per detected photon is

$$\eta_{\text{count}}\sqrt{R} = \frac{q}{|\partial q/\partial B|}, \tag{S50}$$

while for cavity-free fluorescence at the same rates it is

$$F = \sum_j p_j e_j(\Lambda, m_0 + k_{\text{MW}}), \qquad \eta_{\text{count}}\sqrt{R} = \frac{F}{|\partial F/\partial B|}. \tag{S51}$$

The 9.4-fold comparison in main-text Fig. 3c evaluates the selective class at $k_{\text{MW}}(0) = 10\,\mu\text{s}^{-1}$, $\Gamma/\pi = 49$ MHz and $\Lambda = 1.05\Lambda_{\text{th,off}} = 8.12\,\mu\text{s}^{-1}$. We optimise detuning separately for each readout over 0.05-6$\Gamma$ on a 601-point grid followed by bounded refinement; the laser optimum lies at $1.7\Gamma$. The reduced fluorescence result agrees with the explicit-coherence solver to $2.5 \times 10^{-9}$.

Table S6: Same-rate counting comparison used in main-text Fig. 3c. Both readouts share the same pump, spin rates, resonant mixing and 49 MHz kernel width, normalised to an equal detected photon rate equivalent to 1 mW at 600 nm.

| Readout | $\eta_{\text{count}}\sqrt{R}$ (mT) | At 1 mW (pT/$\sqrt{\text{Hz}}$) |
| --- | --- | --- |
| Cavity-free fluorescence | 33.9 | 618 |
| Laser output | 3.6 | 66 |

Table S7: Selective-class example and weak-drive control with $N = 1.27 \times 10^{12}$, $\epsilon = 0.1$ and $\Gamma = 1/T_2$. Units: $f_R$ in MHz, $\Lambda$ in $\mu\text{s}^{-1}$, $B_0$ in $\mu$T and $\eta_{\text{count}}$ in pT/$\sqrt{\text{Hz}}$. The first two rows share pump and bias with different drives; the third uses midpoint pump and half-boundary bias.

| Case and point | $f_R$ | $\Lambda$ | $B_0$ | $n$ | $R$ ($\text{s}^{-1}$) | $\eta_{\text{count}}$ |
| --- | --- | --- | --- | --- | --- | --- |
| Weak, above both | 0.413 | 7.811 | 60.729 | $6.684 \times 10^{10}$ | $1.337 \times 10^{16}$ | 2.704 |
| Main, above both | 3.063 | 7.811 | 60.729 | $4.207 \times 10^{11}$ | $8.413 \times 10^{16}$ | 1.933 |
| Main, midpoint | 3.063 | 7.376 | 126.433 | $1.180 \times 10^{11}$ | $2.361 \times 10^{16}$ | 0.749 |

This matched comparison isolates the mean-response benefit per detected photon; emitter number, absorbed pump power and collection efficiency are separate resource variables. At a much higher pump of $\Lambda = 170\,\mu\text{s}^{-1}$, cavity-free fluorescence improves to 6.5 mT; its saturation limit is 5.1 mT. Comparing that limit with the laser value of 3.6 mT at $\Lambda = 8.12\,\mu\text{s}^{-1}$ gives the factor of 1.4. Only the 9.4-fold comparison uses the same pump for both readouts. Intrinsic laser intensity noise is treated separately in Sec. S5.3 [31].

For any steady state $z$ solving $f(z, B) = 0$, implicit differentiation gives

$$J z_B + f_B = 0, \qquad J = \frac{\partial f}{\partial z}, \tag{S52}$$

where $J$ is the Jacobian and subscript $B$ denotes $\partial/\partial B$. Eliminating the ground population with embedding matrix $E$ and selector $S$ yields

$$z_B = -E(SJE)^{-1} S f_B, \tag{S53}$$

where the field enters $f_B$ through $\partial\delta/\partial B = c_B$, multiplied by $10^6$ when converting from $\mu\text{T}^{-1}$ to $\text{T}^{-1}$.

## S5.2 Narrow-line reference and numerical checks

Table S7 lists the narrow-line points supporting main-text Sec. 4.4. Above both thresholds, the pump is $1.01\Lambda_{\text{th,off}}$ and the bias sits at $\delta = \Gamma/\sqrt{3}$. The midpoint case uses $\Lambda = 7.376\,\mu\text{s}^{-1}$ and half its bright-branch edge, $B_0 = 126.433\,\mu\text{T}$. All three rows use $N = 1.27 \times 10^{12}$, detection fraction $\epsilon = 0.1$ and the echo-based kernel $\Gamma = 1/T_2$.

Centred finite differences with step $10^{-3}\,\mu\text{T}$ agree with Eq. (S53) to better than $8.2 \times 10^{-10}$, with scaled residuals below $1.8 \times 10^{-16}$ and scaled condition numbers of $2.40 \times 10^4$, $4.19 \times 10^3$ and $1.30 \times 10^4$. All three operating points are locally stable, with slowest relaxation rates of 0.027-0.17$\,\mu\text{s}^{-1}$, response times of 6-37$\,\mu$s and 3 dB magnetic bandwidths of 4-27 kHz, so the low-frequency response closely tracks the dc limit.

At 1 Hz, the midpoint point yields $\eta_{\text{count}} = 0.749$ pT/$\sqrt{\text{Hz}}$ and $\eta_{\text{intrinsic}} = 13.16$ pT/$\sqrt{\text{Hz}}$ under the noise formulation below. Its detected flux equals 7.82 mW at 600 nm, quoted as

about 8 mW in the main text, and rescaling the counting value to 1 mW gives 2.1 pT/$\sqrt{\mathrm{Hz}}$. This intrinsic calculation includes emitter and cavity fluctuations under ideal pump, bias and microwave drives.

The emitter count $N = 1.27 \times 10^{12}$ represents a large-mode device. At unit overlap, fixed $\chi$ and round-trip loss $T_{\mathrm{rt}}$, a uniform linear-cavity mode of cross-sectional area $A$ contains

$$N = \frac{T_{\mathrm{rt}}}{2\chi} \frac{A}{\sigma} \tag{S54}$$

emitters. Cross-sections of $2.6 \times 10^{-18}$-$3.8 \times 10^{-17}$ $\mathrm{cm}^2$ inferred from the PL inputs across quantum efficiencies of 0.06-0.87, together with the central proxy $\sigma_{630} = 5.5 \times 10^{-17}$ $\mathrm{cm}^2$, place $N = 1.27 \times 10^{12}$ at a mode area of order $10^4$-$10^5\,\mu\mathrm{m}^2$. Section S5.3 treats the separate compact single-ring design at the 49 MHz linewidth.

## S5.3 Response and intrinsic noise at 100 Hz

### S5.3.1 Linear response and detected-noise convention

For the spectral calculation, we use the independent state vector $\mathbf{z} = (e, u, v, x, y, n)$ with $g$ eliminated and $n = Nq$. With drift Jacobian $J$ in $\mathrm{s}^{-1}$, we define

$$\mathbf{f}_B = \partial_B \dot{\mathbf{z}}, \qquad \mathbf{c}_R = \partial_{\mathbf{z}} R, \qquad R = \epsilon\kappa n, \tag{S55}$$

where $\mathbf{f}_B$ is per tesla and $\kappa$ is in $\mathrm{s}^{-1}$. The linear magnetic transfer function at frequency $f$ in Hz is

$$\mathcal{K}(f) = (2\pi i f I - J)^{-1}, \qquad H_B(f) = \mathbf{c}_R^{\mathsf{T}} \mathcal{K}(f) \mathbf{f}_B, \tag{S56}$$

valid for small fluctuations about a locally stable point on the smooth bright branch.

The intrinsic-noise spectrum combines population jumps, spin-coherence diffusion, stimulated photon emission and cavity escape. Each discrete jump with event rate $a_j$ and state increment $\mathbf{v}_j$ contributes a noise vector

$$\mathbf{b}_j = \sqrt{a_j}\mathbf{v}_j, \qquad a_j = N\gamma_j\rho_{ss} \quad \text{for a transition out of state } s, \tag{S57}$$

with population increments $\pm 1/N$ and photon increments $\pm 1$. The population-coherence diffusion matrix of an emitter jump $L_j$ with rate $\gamma_j$ in $\mathrm{s}^{-1}$ follows from the symmetrised Einstein relation [11],

$$(D_j)_{ab} = \frac{\gamma_j}{2N} \operatorname{Re} \left\langle [L_j^\dagger, A_a][A_b, L_j] + [L_j^\dagger, A_b][A_a, L_j] \right\rangle, \tag{S58}$$

evaluated on the steady density matrix for the population and $(x, y)$ coherence observables $A_a$. Subtracting the classical population covariance $\mathbf{b}_j \mathbf{b}_j^{\mathsf{T}}$ leaves the residual coherence and cross-correlation matrix $M_j$, while pure dephasing enters through its full diffusion matrix.

Writing $\mathbf{h} = \mathbf{c}_R^{\mathsf{T}} \mathcal{K}(f)$, the two-sided detected count-rate PSD and sensitivity are

$$S_R(f) = \sum_j |\mathbf{h}\mathbf{b}_j + d_j|^2 + \sum_j \mathbf{h} M_j \mathbf{h}^\dagger, \qquad \eta(f) = \frac{\sqrt{S_R(f)}}{|H_B(f)|}, \tag{S59}$$

with noise amplitude spectral density $A_R(f) = \sqrt{S_R(f)}$. For detected cavity escape, $\mathbf{v}_j$ removes one intracavity photon and $d_j = \sqrt{\epsilon\kappa n}$ records the same photon at the detector; combining the direct and cavity-mediated amplitudes before squaring captures their exact correlation and includes detector shot noise automatically. Undetected escape has rate $(1 - \epsilon)\kappa n$ and $d_j = 0$, and all other direct terms vanish.

### S5.3.2 Reference ring and noise budget

Reference ring A uses the selective class at point A of main-text Fig. 4 with $\Gamma/\pi = 49$ MHz. At 630 nm, taking $n_g = 2.2$, $Q_L = 10^7$, $\Gamma_{\mathrm{ov}} = 0.20$, $\sigma_{630} = 5.5 \times 10^{-17}$ $\mathrm{cm}^2$ and $\rho_{630} = 6.0 \times 10^{16}$ $\mathrm{cm}^{-3}$ yields

$$\kappa = 298.99\,\mu\mathrm{s}^{-1}, \qquad G = 8993.77\,\mu\mathrm{s}^{-1}, \qquad \chi = 3.324 \times 10^{-2}. \tag{S60}$$

The pump $\Lambda = 40\,\mu\mathrm{s}^{-1}$ lies between the thresholds 33.65 and $60.48\,\mu\mathrm{s}^{-1}$. Setting the unsaturated excited fraction equal to $\chi$, namely $e^0(k_{\mathrm{MW}}(B_{\mathrm{edge}})) = \chi$, gives the bright-branch boundary and operating bias

$$B_{\mathrm{edge}} = 1.495\,\mathrm{mT}, \qquad B_0 = 0.8B_{\mathrm{edge}} = 1.196\,\mathrm{mT}, \tag{S61}$$

both measured from spin resonance on a smooth bright flank.

With a 1 cm pumped ring circumference, $1\,\mu\mathrm{m}$ active width and 90 nm film thickness, giving an active area of 0.010 $\mathrm{mm}^2$ and a volume of 900 $\mu\mathrm{m}^3$, the coupled count is $N = \rho_{630}V = 5.40 \times 10^7$. The steady state is locally stable with $n = 1.86 \times 10^5$ intracavity photons. At $\epsilon = 0.10$, the detected photon rate is $R = \epsilon\kappa n = 5.58 \times 10^{12}$ $\mathrm{s}^{-1}$, or $1.76\,\mu\mathrm{W}$ at 630 nm.

At 100 Hz, ring A gives $|H_{B,A}| = 1.90 \times 10^{16}$ $\mathrm{counts\,s^{-1}\,T^{-1}}$ and $A_{R,A} = 4.18 \times 10^7$ $\mathrm{counts\,s^{-1}}/\sqrt{\mathrm{Hz}}$, yielding an intrinsic sensitivity of $\eta_A = 2.20$ $\mathrm{nT}/\sqrt{\mathrm{Hz}}$. At the same count rate, Poisson noise alone gives $A_{\mathrm{P}} = \sqrt{R} = 2.36 \times 10^6$ $\mathrm{counts\,s^{-1}}/\sqrt{\mathrm{Hz}}$ and $\eta_{\mathrm{count}} = 124$ $\mathrm{pT}/\sqrt{\mathrm{Hz}}$.

In the two-sided power spectrum at A, grouping each jump with its coherence cross terms, stimulated emission accounts for 45.37% of the noise power and cavity escape for 45.65%, split into 43.02% from undetected escapes and 2.63% from detected escapes. Pair formation adds 4.32%, pair return 2.14% and pure dephasing 1.31%, with optical pumping at fixed mean pump rate, spontaneous emission and longitudinal spin relaxation supplying the remainder. Keeping the cavity dynamics and loaded loss unchanged while collecting every escaping photon at $\epsilon = 1$ improves the intrinsic sensitivity at A by only 0.14%, because intensity fluctuations generated inside the cavity dominate the output noise.

Moving the bias of the same ring further from the threshold edge to $B_0 = 0.5B_{\mathrm{edge}} = 0.748$ mT lowers the slope slightly to $|H_B| = 1.69 \times 10^{16}$ $\mathrm{counts\,s^{-1}\,T^{-1}}$ but reduces the noise amplitude to $2.70 \times 10^7$ $\mathrm{counts\,s^{-1}}/\sqrt{\mathrm{Hz}}$, improving the intrinsic sensitivity to 1.60 $\mathrm{nT}/\sqrt{\mathrm{Hz}}$ even though the Poisson benchmark rises from 124 to 221 $\mathrm{pT}/\sqrt{\mathrm{Hz}}$.

### S5.3.3 Conditional performance targets

Reaching a target sensitivity $\eta_\star$ requires $A_R \leq \eta_\star|H_B|$, or relative to reference ring A,

$$\frac{|H_B|}{|H_{B,A}|}\,\frac{A_{R,A}}{A_R} \;\geq\; \frac{\eta_A}{\eta_\star}. \tag{S62}$$

Table S8 evaluates the two one-sided limits of this bound at 100 Hz: the minimum response required at fixed noise $A_{R,A}$, and the maximum noise allowed at fixed response $|H_{B,A}|$.

At the detected flux of ring A, both fixed-response noise bounds lie below the shot-noise floor; even at the Poisson limit, reaching 500 or 100 $\mathrm{fT}/\sqrt{\mathrm{Hz}}$ would call for response increases by factors of 248 and 1240, respectively. Because changing bias, cavity loss or active volume alters both slope and noise together, Table S8 serves as a budget benchmark rather than a prediction for ring A. Technical pump fluctuations, heating, microwave noise and detector noise add further device-level constraints beyond this intrinsic spectrum.

Table S8: Conditional single-ring response and noise targets at 100 Hz. Each bound holds the other quantity fixed at its reference value at ring A.

| Target $\eta_\star$ | Required ratio | Min. $|H_B|$ at fixed $A_{R,A}$ | Max. $A_R$ at fixed $|H_{B,A}|$ |
| $(\mathrm{fT}/\sqrt{\mathrm{Hz}})$ | $\eta_A/\eta_\star$ | $(\mathrm{counts\,s^{-1}\,T^{-1}})$ | $(\mathrm{counts\,s^{-1}}/\sqrt{\mathrm{Hz}})$ |
|---|---|---|---|
| 500 | $4.40 \times 10^{3}$ | $8.37 \times 10^{19}$ | $9.51 \times 10^{3}$ |
| 100 | $2.20 \times 10^{4}$ | $4.18 \times 10^{20}$ | $1.90 \times 10^{3}$ |


\end{document}